\documentclass[aps,prd,reprint,amsmath,amssymb,nofootinbib,floatfix]{revtex4-2}
\usepackage[T1]{fontenc}
\usepackage{graphicx,booktabs,mathtools,microtype}
\usepackage{xcolor}
\usepackage[colorlinks=true,linkcolor=blue!50!black,citecolor=blue!50!black,urlcolor=blue!50!black]{hyperref}
\newcommand{\tg}{\tilde{\gamma}}
\newcommand{\Khat}{\hat{K}}
\newcommand{\cbar}{\bar{\chi}}
\newcommand{\abar}{\bar{\alpha}}
\newcommand{\Abar}{\overline{\tilde{A}}}
\newcommand{\dd}{\mathrm{d}}
\newcommand{\Dzero}{\partial_0}
\newcommand{\TF}{\mathrm{TF}}
\newcommand{\scri}{\mathscr{I}^{+}}

\DeclareMathAlphabet{\mathscr}{OMS}{cmsy}{m}{n}
\graphicspath{{figures/}}

\newenvironment{widefigure}{\begin{figure*}[t]\centering}{\end{figure*}}

\begin{document}
\title{Hyperboloidal evolution of binary black hole systems}
\author{Hengrui Zhu}
\email{hz0693@princeton.edu}
\author{J\'anos \"Ost\"or}
\email{jostor@princeton.edu}
\affiliation{Department of Physics, Princeton University, Princeton, New Jersey 08544, USA}
\date{\today}
\begin{abstract}
Gravitational radiation is unambiguously defined only at future null infinity, yet numerical-relativity simulations of binary black hole mergers typically reach it by extrapolation or by a separate characteristic evolution.
We report on successful free evolutions of the Z4c system in \texttt{AthenaK} on three-dimensional compactified hyperboloidal slices where both the moving punctures and future null infinity are captured, and the latter is an evolved regular boundary surface on our grid.
First, we demonstrate stable gauge evolution of a single black hole starting from wormhole data, and by reconstructing its Penrose diagram we show that the evolving hyperboloidal slice remains horizon penetrating and settles toward a trumpet while remaining regular at null infinity.
Second, we present a nearly head-on evolution of an equal-mass black hole binary with aligned dimensionless spins $\chi=0.5$, in three dimensions with no symmetry assumptions. The Bondi news and the gravitational strain can be directly read off at null infinity and supertranslated to the superrest frame of the remnant.
Finally, we show that the waveform, the constraints, and the consistency conditions at future null infinity converge appropriately under refinement. 
Hyperboloidal evolution is thus shown to be a practical route towards accurate binary black hole waveforms. 
\end{abstract}
\maketitle
\section{Introduction}\label{sec:introduction}
Gravitational waves from an isolated source are unambiguously defined only at future null infinity, $\scri$, where the asymptotic symmetry group gives gauge-invariant meaning to quantities such as the radiated energy, momentum, and gravitational memory~\cite{Bondi:1962px,Sachs:1962wk,Sachs:1962zza}.
Numerical simulations of compact binaries, however, are almost always performed on truncated Cauchy slices that terminate at a finite, timelike outer boundary.
The waveform is then obtained by extrapolating the finite-radius boundary data~\cite{Boyle:2009vi} or by a separate characteristic evolution that transports worldtube data to $\scri$~\cite{Bishop:1996gt,Reisswig2009,Barkett2020,Moxon:2020gha,Moxon2021}.
Both of these options introduce an artificial boundary whose conditions are approximate, and both postpone the wave extraction in the asymptotic frame to post-processing~\cite{Mitman:2021xkq}.\footnote{An exception is Cauchy-characteristic matching as in Ref.~\cite{Ma:2023qjn}, which couples the Cauchy and characteristic regions through characteristic fields and evolves them simultaneously.}

Hyperboloidal slices offer an elegant alternative~\cite{Friedrich1983,Frauendiener:2000mk}.
Using a conformal compactification~\cite{Penrose1963} and scri-fixing coordinates~\cite{Zenginoglu2008,Zenginoglu:2008pw}, $\scri$ can be placed at a finite coordinate location where gravitational radiation can simply be read off directly, with no imposed physical boundary conditions. The price is that the conformally rescaled Einstein equations contain formally singular terms at $\scri$, which have regular limits only if certain geometric compatibility conditions hold. 

Existing approaches to the hyperboloidal initial value problem differ primarily in their treatment of these formal singularities. Historically, it was Friedrich~\cite{Friedrich1983} who first obtained a manifestly regular system of the conformal Einstein field equations, by enlarging the set of dynamical variables to include the conformal factor, Schouten tensor, and rescaled Weyl tensor. This approach allowed him to prove well-posedness of the hyperboloidal initial value problem~\cite{Friedrich1983}, as well as other nonlinear stability results~\cite{friedrich_existence_1986}. Several subsequent numerical studies implemented this formalism, focused largely on weak-field evolutions and nonlinear perturbations of a single black hole~\cite{frauendiener_numerical_2002,frauendiener_numerical_1998,Hubner:2000pb,frauendiener_fully_2025}.

Instead of enlarging the system, the formally singular terms can also be cured by elliptically solving the Hamiltonian constraint for the conformal factor on every time step. Such elliptic-hyperbolic approaches on constant-mean-curvature slices were developed by Moncrief and Rinne~\cite{MoncriefRinne2009} and Bardeen, Sarbach and Buchman~\cite{Bardeen:2011ip}, with Rinne also demonstrating stable numerical evolutions of the scheme for nonlinear scattering near Schwarzschild~\cite{Rinne2010}, later extended to Einstein--matter systems~\cite{Rinne:2013qc,Morales:2016rgt}.

Hilditch and collaborators introduced~\cite{Hilditch:2016xzh} the so-called dual-foliation approach: instead of solving the conformal field equations, it is the physical field equations that are merely written in terms of a compactified coordinate basis. To guarantee regularity at $\scri$, each variable is simply rescaled by an appropriate factor along with a choice of specific generalized harmonic gauge source functions~\cite{gasperin_weak_2019,duarte_regularizing_2022,duarte_peeling_2022}. Fully nonlinear studies in this formalism have only been carried out in spherical symmetry~\cite{Peterson:2024bxk,peterson_strong_2025}.

Nützi introduced a frame-based formulation~\cite{Nutzi:2023uly,Nutzi:2025kqc} that prescribes the conformal factor and regularizes the field equations by promoting the rescaled Weyl curvature and metric connection to evolving fields. Most recently, Zenginoğlu, Nützi and Bernuzzi combined this formulation with scri-fixing in an exterior hyperboloidal layer, both to extract a binary black hole waveform from the worldtube data of an interior Cauchy evolution (without feedback to the interior), and to match two-way to a generalized harmonic interior evolution of a single perturbed Schwarzschild black hole~\cite{zenginoglu_hyperboloidal_2026}.

In some sense the most attractive approach to the hyperboloidal initial value problem is a \textit{free} evolution of a \textit{metric} formulation: with the conformal factor prescribed, the Einstein equations for the conformally rescaled metric are evolved with one of the standard formulations in numerical relativity, such as generalized harmonic~\cite{Pretorius:2004jg,Pretorius:2005gq,Lindblom:2005qh}, BSSN~\cite{Shibata:1995we,Baumgarte:1998te}, or conformal Z4~\cite{Bona:2003fj,Bernuzzi:2009ex,Alic:2011gg,Hilditch2013}. This approach was pioneered by Zenginoğlu~\cite{Zenginoglu:2007it,Zenginoglu:2008pw}, who showed that the conformal factor can be prescribed a priori as a function of the coordinates, with $\scri$ at a time-independent coordinate location, and that with an appropriate choice of generalized harmonic gauge source function each of the formally singular terms attains a regular limit at $\scri$; whether these terms can be evaluated stably in a numerical evolution was left open~\cite{Zenginoglu:2008pw}. The first stable numerical evolutions of this kind were obtained in spherical symmetry by Vañó-Viñuales, Husa and Hilditch~\cite{Vano-Vinuales:2014koa} for a self-gravitating scalar field with the generalized BSSN and conformal Z4 formulations. Subsequent work in spherical symmetry included black hole evolutions from trumpet initial data~\cite{Vano-Vinuales:2014ada,Vano-Vinuales:2015lhj,Vano-Vinuales:2023yzs}, a study of gauge conditions that also places a grid point on $\scri$~\cite{Vano-Vinuales:2017qij}, reference metrics for the gauge source functions together with the first nonlinear evolutions using hyperboloidal layers~\cite{Vano-Vinuales:2024tat}, and Einstein--Maxwell--Klein--Gordon evolutions, including collapse to a Reissner--Nordström black hole~\cite{Alvares:2025jjm}. Most recently, Vañó-Viñuales extended the approach to three dimensions, with nonlinear evolutions of gauge waves and of constraint-violating gravitational waves near Minkowski spacetime~\cite{Vano-Vinuales:2026izp}.

Extending hyperboloidal evolution to black hole binaries poses three difficulties.
First, the outer boundary is a sphere: Cartesian refinement is a natural choice in the strong-field regime, whereas spherical patches are needed to resolve a compact outer boundary~\cite{Pollney:2009yz,Reisswig:2012nc}.
Second, the conformally rescaled equations contain terms that are formally singular at $\scri$, whose finite limits must be evaluated consistently with the adjacent interior data.
Third, the gauge conditions must be chosen such that they keep the outer boundary null (so that $\scri$ stays at a fixed grid location, through which no physical wave enters), and still connect smoothly to a moving-puncture gauge in the strong-field regime.

In this work, we present a hyperboloidal numerical relativity solver in \texttt{AthenaK}~\cite{Stone2024,Zhu2025}, building on the Z4c formulation~\cite{Bernuzzi:2009ex,Hilditch2013,Daszuta2021}, that tackles these difficulties.
A Cartesian mesh with adaptive refinement around the punctures is joined to cubed-sphere shells whose outermost surface is $\scri$ itself.

We keep $\scri$ on the grid as a separate surface with its own evolution equations, with the limits of singular terms evaluated there through a reconstruction shared with the adjacent interior data. We drive the outer lapse and shift toward a stationary hyperboloidal slice on which the boundary remains identically null, while near the black holes a standard moving-puncture gauge is used.
Our approach is similar to that of Vañó-Viñuales~\cite{Vano-Vinuales:2026izp} insofar as the prescribed conformal factor, scri-fixing, and the conformal Z4 framework are concerned, but differs from it in three respects, namely that work's use of a generalized-harmonic-type gauge on a perturbed Minkowski background, a single staggered spherical-polar grid, and a boundary treatment in which no grid point lies on $\scri$ and pertinent boundary values are extrapolated. In contrast to this, we evolve black holes through merger on one single regular composite domain with $\scri$ explicitly on the grid.
We demonstrate the robustness of our scheme with both convergent single black hole evolution and, to the best of our knowledge, the first black hole binary evolution on hyperboloidal slices without symmetry assumptions.

The paper is organized as follows.
We introduce the formulation in Sec.~\ref{sec:formulation}, and its numerical implementation in Sec.~\ref{sec:discrete}.
We present results from a single black hole evolution in Sec.~\ref{sec:single-hole}, and binary evolution in Sec.~\ref{sec:binary}.
We conclude in Sec.~\ref{sec:discussion}.
The appendices collect the complete evolution and gauge equations, the binary initial data, and details of the discretization.
We use geometrized units with $G=c=1$ and quote times, masses, and lengths in units of a reference mass $M_0$, the total Christodoulou mass of the system.
The equations are written in units in which the mean curvature of the slices approaches $-3$ at $\scri$, which corresponds to $M_0=1/3$.

\section{Hyperboloidal Z4c Formulation}\label{sec:formulation}

We write the conformally rescaled Einstein equations on hyperboloidal slices using the Z4c notation of Refs.~\cite{Bernuzzi:2009ex,Hilditch2013,Daszuta2021}.
Each slice extends from the black holes to future null infinity, $\scri$, which is placed at a fixed coordinate radius on the grid.
Including this surface in the evolution requires the lapse and shift to keep it null as the spatial metric evolves.
It also requires us to evaluate the limits of terms in the conformally rescaled equations that are formally singular there.
We describe how these requirements enter the formulation below and give the full evolution and gauge equations in Appendices~\ref{app:geometry} and~\ref{app:gauge}.

\subsection{Conformal compactification and evolution variables}

Let $g_{ab}$ be the physical spacetime metric and $\bar g_{ab}=\Omega^2 g_{ab}$ the conformally rescaled metric.
We prescribe the conformal factor $\Omega$ as a time-independent function of the compactified radius $r=|\vec{x}|$, with $\Omega>0$ in the interior and $\Omega=0$ at $r=1$.
Following the construction of hyperboloidal layers~\cite{Zenginoglu:2010cq}, we take $\Omega=\Omega_0$ on an interior plateau $r\le r_0$, so that terms involving spatial derivatives of $\Omega$ vanish near the black holes.
Near $\scri$ we choose $\Omega=(1-r^2)/2$, which gives a simple zero with $\partial_r\Omega|_1=-1$.
Across a transition layer we blend the interior and exterior profiles with a weight function $w(z)$, where $z$ increases from zero at the inner radius for the transition layer to one at the outer radius.
Specifically, we choose
\begin{equation}
 w(z)=
 \frac{\displaystyle\int_0^z u^6(1-u)^6\,\dd u}
      {\displaystyle\int_0^1 u^6(1-u)^6\,\dd u},
 \qquad 0\le z\le1,
\end{equation}
and set $w$ to zero for $z<0$ and to unity for $z>1$.
Note that since the first six derivatives of $w(z)$ vanish at both endpoints, the resulting blend is $C^6$ and therefore harmless in our fourth-order discretization.

On each slice, the conformal rescaling gives $\bar\gamma_{ij}=\Omega^2\gamma_{ij}$ for the spatial metric and $\abar=\Omega\alpha_{\rm phys}$ for the lapse, with the same shift $\beta^i$ in both metrics.
We then apply the usual Z4c decomposition to $\bar\gamma_{ij}$, writing $\tg_{ij}=\cbar\bar\gamma_{ij}$ with $\cbar=(\det\bar\gamma_{ij})^{-1/3}$ so that $\det\tg_{ij}=1$.
The relation to the usual Z4c variable $\chi_{\rm Z4c}=(\det\gamma_{ij})^{-1/3}$ follows from $\det\bar\gamma_{ij}=\Omega^6\det\gamma_{ij}$,
\begin{equation}
 \cbar=\frac{\chi_{\rm Z4c}}{\Omega^2},
 \qquad
 \tg_{ij}=\cbar\bar\gamma_{ij}=\chi_{\rm Z4c}\gamma_{ij}.
\end{equation}

Instead of the trace-free part of the physical extrinsic curvature, we evolve the rescaled variable $\Abar_{ij}=\tilde A_{ij}/\Omega$, where $\tilde A_{ij}=\chi_{\rm Z4c}(K_{ij}-\gamma_{ij}K/3)$ is the usual Z4c variable.
For the trace we retain $\Khat=K-2\Theta$, where $K$ is the physical mean curvature and $\Theta$ is the physical Z4 scalar.
The physical fields in the interior are therefore recovered from
\begin{equation}
 \begin{aligned}
  \gamma_{ij}&=\frac{\tg_{ij}}{\cbar\Omega^2},
  & \alpha_{\rm phys}&=\frac{\abar}{\Omega},\\
  K_{ij}&=\frac{\Abar_{ij}}{\cbar\Omega}
          +\tfrac13\gamma_{ij}K,
  & K&=\Khat+2\Theta.
 \end{aligned}
 \label{eq:physical}
\end{equation}
We evolve $\tilde\Gamma^i$ independently from the metric.
Its difference from the contracted Christoffel symbol $\widehat\Gamma^i$ of $\tg_{ij}$ determines the spatial Z4 constraint,
\begin{equation}
 \widehat\Gamma^i=\tg^{jk}\widetilde\Gamma^i{}_{jk},
 \qquad
 Z_i=\tfrac12\tg_{ij}
      \left(\tilde\Gamma^j-\widehat\Gamma^j\right).
\end{equation}
We use Cartesian components globally, for all fields, including on the spherical patches. 

\subsection{Gauge conditions}\label{sec:gauge}

Near the black holes, the coordinates must accommodate the motion of the punctures, while in the far zone they must keep the hyperboloidal slices attached to $\scri$ at a fixed coordinate radius $r=1$.
We use a moving-puncture gauge~\cite{Campanelli:2005dd,Baker:2005vv} in the interior and transition smoothly to a hyperboloidal gauge by blending the complete gauge right-hand sides across a radial layer.
For the inner gauge, we also include a telegrapher lapse condition which improves the robustness of the standard 1+log condition against gauge shocks~\cite{Zhu:2026mhn,ZhuTruongInPrep,Alcubierre:2002kk}.

To specify the outer gauge, we choose a stationary hyperboloidal slice whose lapse and shift supply the values toward which we drive the coordinates in this outer layer.
We construct this reference slice in the Schwarzschild spacetime of mass $M_0$, using the height-function method of Ref.~\cite{Vano-Vinuales:2024tat} with formally the same prescribed $\Omega(r)$ used in the evolution.
The reference slice is spherically symmetric and approaches a constant-mean-curvature hyperboloid towards $\scri$.
We drive the outer lapse and shift toward their reference values and $\Khat$ toward the asymptotic mean curvature of the reference slice.
We compute fixed source terms from the reference fields so that the outer gauge equations admit this slice as a stationary solution (see also Ref.~\cite{Ohme:2009gn}).
The same reference fields enter the evaluation of spatial derivatives and numerical dissipation described in Sec.~\ref{sec:discrete}.

The outer shift obeys a Gamma-driver condition in its second-order form~\cite{Alcubierre:2002kk} (for details, see Appendix~\ref{app:gauge}): the shift is driven by an auxiliary vector $\Upsilon^i$, which is sourced by $\partial_t\tilde\Gamma^i$ and damped. In addition, a restoring term drives $\beta^i$ toward $-x^i$ as $r\to1$.
At $r=1$ however, in order to keep $\scri$ null the normal component of the shift has to depend on the instantaneous spatial metric. We make this explicit below, and use it to close the evolution equations on $\scri$.

\subsection{Regularity and the evolved surface at null infinity}\label{sec:scri-closure}

To keep $\scri$ at a fixed coordinate location, the normal to $r=1$ must remain null with respect to $\bar g_{ab}$.
This normal is proportional to $\partial_a r=(0,n_i)$, where $n_i=\partial_i r=x_i$ on the unit sphere.
Writing $Q=\tg^{ij}n_i n_j$, the null condition becomes
\begin{equation}
 \bar g^{ab}\partial_a r\,\partial_b r
 =\cbar Q-\frac{(\beta^i n_i)^2}{\abar^2}=0.
\end{equation}
Thus the evolved spatial metric $\cbar$ fixes the magnitude of the normal shift $\beta^i n_i$ once we choose the lapse $\abar$. 
We set $\abar=1$, choose a purely radial shift, and take the sign appropriate for future null infinity, which yields
\begin{equation}
 \abar=1,
 \qquad
 \beta^i=-\sqrt{\cbar Q}\,x^i.
 \label{eq:scrivalues}
\end{equation}
This shift agrees with the outer gauge target of $\beta^i=-x^i$ when $\cbar Q=1$. Thus, we identically enforce the null condition on $\scri$ through these algebraic conditions.

Note that the outer shift driver (Appendix \ref{app:gauge}) has three superluminal gauge modes, one longitudinal and two transverse, whose characteristics point inward at $\scri$. 
By requiring $r=1$ to always remain null, and setting the angular components of the shift to zero, the algebraic closure in Eq.~\eqref{eq:scrivalues} supply the three conditions that these ingoing modes require.

Consider next the evolution equations for the geometric fields at $r=1$.
For each evolved field $U \in \Big\{\cbar,\Khat,\Theta,\Abar_{ij},\tilde\Gamma^i\Big\}$, we write the bulk equation as
\begin{equation}\label{eq:schematic_scri_system}
 \partial_t U=R_U+\frac{S_U}{\Omega},
\end{equation}
where $R_U$ is regular at $\scri$ and numerators of the formally singular terms are all collected in $S_U$. 
For a smooth solution, boundedness of $\partial_t U$ requires $S_U$ to vanish at $\scri$.
Since $\Omega$ has a simple zero there, expanding both functions in $r$ at fixed angle gives
\begin{equation}
 \lim_{r\to1^-}\frac{S_U}{\Omega}
 =\left.\frac{\partial_r S_U}{\partial_r\Omega}\right|_1
 =-\left.\partial_r S_U\right|_1.
\end{equation}
The evolution at the boundary thus depends on how the fields approach $\scri$ from the interior. We evaluate this limit by fitting a polynomial from the interior grid points and analytically differentiating it. 

For a finite numerical resolution, the evolved fields will deviate from the exact $\scri$ regularity relations. We monitor these deviations through the residuals
\begin{align}
 \mathcal C_{\cbar}&=\cbar-Q^{-1},
 \qquad
 \mathcal C_{\Khat}=\Khat+3,
 \nonumber\\
 \mathcal C_\Theta&=\Theta,
 \qquad
 \mathcal C_{\tilde\Gamma}^i
 =\tilde\Gamma^i-\widehat\Gamma^i,
 \nonumber\\
 \mathcal C_{\Abar,ij}
 &=\Abar_{ij}-[\cbar\bar D_i\bar D_j\Omega]^{\TF},
\end{align}
where $\bar D_i$ is the covariant derivative of $\bar\gamma_{ij}$ and $\TF$ denotes the trace-free part with respect to it.
The vanishing of these residuals (together with the Momentum constraint $\mathcal M_i$) implies the vanishing of the numerators $S_U$ at $\scri$. To see this, note that the gauge~\eqref{eq:scrivalues} implies $\bar n^a\partial_a\Omega=-\sqrt{\cbar Q}$, and thus the conformal mean curvature
$\bar{K}=(K-3\bar n^a\partial_a\Omega)/\Omega$ remains finite only if $K=-3\sqrt{\cbar Q}$. 
Given $\Theta=0$ and the asymptotic value $\Khat=-3$ on the reference slice (i.e. $\mathcal C_{\Khat}=0$), this requires $\cbar Q=1$ ($\mathcal C_{\cbar}=0$), which is the
limit $\Omega\to0$ of the Hamiltonian constraint, namely $|\bar D\Omega|^2_{\bar\gamma}=K^2/9$.
The residuals $\mathcal C_\Theta$ and $\mathcal C_{\tilde\Gamma}$ are the usual Z4 constraints.
Finally, $C_{\Abar,ij}=0$ is the 3+1 form of condition $[\bar\nabla_a\bar\nabla_b\Omega]^{\TF}=0$  which the rescaled vacuum equations impose at $\Omega=0$, and which guarantees the null generators of $\scri$ remaining shear free.

For $U \in \Big\{\cbar,\Khat,\Theta,\Abar_{ij},\tilde\Gamma^i\Big\}$, at $r=1$ we add weak penalties proportional to $S_U$ and $\mathcal C_U$ to the regular right-hand side of \eqref{eq:schematic_scri_system} (see Appendix \ref{sec:appendix_scri_penalty}). Both penalties vanish when the surface conditions hold, but they help stabilize the numerical solution at the boundary.

Finally, the prescribed shift at the boundary~\eqref{eq:scrivalues} changes in time since $\cbar$ and $\tg_{ij}$ evolve there. Differentiating it at a fixed gridpoint gives
\begin{equation}
 \begin{aligned}\label{eq:scri_gauge_tderivs}
  \dot\beta^i&=-x^i\frac{\dot\cbar Q+\cbar\dot Q}{2\sqrt{\cbar Q}},\\
  \dot Q&=-\tg^{ik}n_i\dot\tg_{kl}\tg^{lj}n_j,
 \end{aligned}
\end{equation}
where overdots denote time derivatives. Since the right-hand side of the shift driver~\eqref{eq:outer_shift} contains $\partial_r\beta^i$, we choose the value of $\partial_r\beta^i$ so that \eqref{eq:outer_shift} is consistent with \eqref{eq:scri_gauge_tderivs}. We take the radial derivatives of $\beta^i$ near $\scri$ from a Hermite polynomial that passes through the unchanged interior gridpoints with this derivative value. By \eqref{eq:aux}, the difference $\Upsilon^i-\tilde\Gamma^i$ is advected outward through $\scri$, so there we set $\Upsilon^i$ to $\tilde\Gamma^i$ plus this difference extrapolated from the interior.

The fixed lapse $\abar=1$ likewise requires $\partial_t\abar=0$ on $\scri$ for consistency.
Unlike for the shift, we do not adjust any radial derivative so that the lapse equation \eqref{eq:outer_lapse} gives this value.
Instead, we simply evaluate the right-hand side of \eqref{eq:outer_lapse} on $\scri$ at $\abar=1$, with its singular $\Omega$-pole term taken by the same radial limit, and call the result the \emph{lapse defect}. It vanishes when the interior gauge condition is consistent with the lapse imposed at $\scri$.
We monitor the lapse defect and the regularity residuals $\mathcal C_U$ in the single- and binary- BH evolutions of Secs.~\ref{sec:single-hole} and~\ref{sec:binary}.

\section{Numerical implementation}\label{sec:discrete}
\subsection{Composite grid}\label{sec:grid}
We use the same $N\times N\times N$ mesh block dimensions throughout the grid.
In the Cartesian core, the blocks are adaptively refined to resolve the moving punctures, while in the exterior they form cubed-sphere shells extending to $\scri$ [see Fig.~\ref{fig:grid}]~\cite{Ronchi1996,Thornburg:2004dv,Pollney:2009yz}.
We vary the common block resolution $N$ to study convergence.
At the outer edge of the shells, $\scri$ lies one radial gridpoint beyond the last interior grid points.
We store the nodes on $\scri$ separately and advance them together with the adjacent interior gridpoints.

\begin{widefigure}
\includegraphics[width=\linewidth]{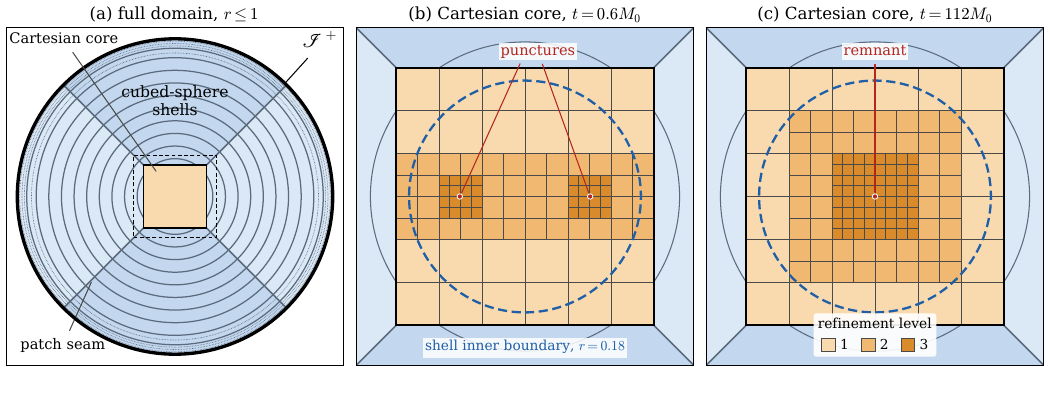}
\caption{The composite grid in the equatorial plane.
(a) Cubed-sphere shells extending from the Cartesian core to future null infinity, $\scri$, at compactified radius $r=1$; circles are the boundaries of the radial layers, the two outermost of which are subdivided, and the diagonals are the seams between patches.
(b), (c) Enlargement of the dashed square, showing the mesh blocks of the Cartesian core cut by the plane $z=0$ in a binary evolution before and after merger.
Each square is a block of $N^3$ cells, shaded by refinement level.
The refinement is adaptive: it follows the two punctures during the plunge and regrids around the remnant after merger.
The dashed circle is the inner boundary of the shells; between it and the edge of the Cartesian box the two representations overlap and are evolved together.}\label{fig:grid}
\end{widefigure}

In the overlap between the Cartesian core and the cubed-sphere shells, we sample both solutions at common points and add a penalty proportional to their difference.
These penalties act on both grids, and give a nonpositive contribution to their combined discrete energy.
All block boundaries exchange ghost values by six-point interpolation.

In the binary evolutions, refinement follows the tracked punctures and resolves the region around each apparent horizon~\cite{Bruegmann:2006ulg,Clough:2015sqa,Rashti:2023wfe}.
For the single BH tests however, we only used one static refinement.
See Appendix~\ref{app:discrete} for the grid dimensions, refinement criteria, and overlap penalties.

\subsection{Discretization}\label{sec:fd}
Spatial derivatives are fourth-order centered finite differences with upwind-biased advection terms, except for the angular directions in the outer shells for the binary case, where we use sixth-order differencing to beat down truncation-error-induced offset in the waveform at higher angular modes.
All derivatives act on the differences of each field with respect to the stationary reference of Sec.~\ref{sec:gauge}, the derivatives of the which are computed analytically.
In the binary evolutions, the conditions $\det\tg=1$ and $\tg^{ij}\Abar_{ij}=0$ are enforced algebraically after every stage.

We suppress short wavelength numerical noise with eighth-order Kreiss--Oliger dissipation~\cite{Gustafsson2013,Babiuc:2007vr}.
Radial dissipation is reserved only for the strong-field region, while angular dissipation extends farther into the spherical shells.
In the shells we apply dissipation to the deviation from the stationary reference, so the reference itself is preserved (see Appendix~\ref{app:discrete} for details).

We advance the coupled volume and surface equations with a multirate fourth-order Runge--Kutta method that allows individual blocks to take smaller steps~\cite{Sandu2015,Gunther2015,Sarshar2019,Schnetter:2003rb}.
Within each convergence series we vary the block resolution $N$ and scale the associated grid spacings and time steps accordingly.

\subsection{Diagnostics}\label{sec:diagnostics}
To quantify convergence, we measure the usual Hamiltonian and momentum constraints associated with the physical metric of Eq.~\eqref{eq:physical},
\begin{equation}\begin{gathered}
 \mathcal H={}^{(3)}R_{\rm phys}+K^2-K_{ij}K^{ij},\\
 \mathcal M_i=D^{\rm phys}_jK^j{}_i-\partial_iK,
\end{gathered}\end{equation}
evaluated in regular conformal combinations (Appendix~\ref{app:discrete}); the Momentum and Z4C $Z$ vectors are contracted with the appropriate physical inverse metric.
For a scalar magnitude $C_p$ and coordinate-volume quadrature weight $v_p$ we compute
\begin{equation}
 \|C\|_{L^2(\mathcal D)}=\left(\sum_{p\in\mathcal D}v_pC_p^2\right)^{1/2}
\end{equation}
over the exterior of the apparent horizons~\cite{Gundlach1998}.

To obtain the waveform, we compute the Bondi news directly from the boundary data at $\scri$. 
As a check on the extraction, we recover news below $2\times10^{-14}$ for Minkowski, Schwarzschild, and rotating and retarded-time-translated Schwarzschild metrics of the kind used to test characteristic extraction~\cite{Barkett2020}.

\section{Single black hole}\label{sec:single-hole}
We first evolve a single Schwarzschild black hole of mass $M_0$ in three spatial dimensions.
While the initial data are spherical, the underlying discretization breaks the symmetry.
This test serves as a good first validation of both the interior gauge evolution from the wormhole data towards the trumpet, as well as the numerical convergence of the constraints and $\scri$ consistency conditions.

The initial slice is the stationary reference of Sec.~\ref{sec:gauge}.
In its central region it is an isotropic wormhole slice. Specifically, we choose $x^i=kX^i$, $k=0.1012$, $\rho=r/k$, and $M=M_0$,
\begin{equation}\begin{gathered}
 \psi=1+\frac{M}{2\rho},\qquad R=\rho\psi^2,\\
 \cbar=\frac{k^2}{\Omega_0^2\psi^4},\qquad
 \abar =\frac{\Omega_0}{\psi^2},\\ \Abar _{ij}=0,\\ \Khat=\Theta=\tilde\Gamma^i=B_i=\Upsilon^i=0.
\end{gathered}\end{equation}
A smooth transition of the height function over $r_0<r<0.97$ joins this region to a constant-mean-curvature hyperboloid that ends on $\scri$~\cite{Vano-Vinuales:2024tat} (our hyperboloidal initial data satisfies this, see also Ref.~\cite{Buchman:2009ew} and Appendix \ref{app:initial-data} for details).
The initial shift follows from the same construction.

\subsection{Gauge evolution from the wormhole to the trumpet}\label{sec:penrose}
The initial slice passes through the bifurcation sphere and reaches the second asymptotic end at the puncture, while its outer part ends on $\scri$.
To show how this slice evolves, we reconstruct a double-null chart from the numerical data along a radial ray.
The two radial null speeds $c_\pm$ on the ray satisfy
\begin{equation}\begin{gathered}
 A c^2+2Bc+C=0,\\
 \mathrm{where}~A=\tg _{rr}/\cbar,\quad B=\tg _{ri}\beta^i/\cbar,\\
 C=\tg _{ij}\beta^i\beta^j/\cbar-\abar ^2,
\end{gathered}\end{equation}
for which we use the evolved fields evaluated on the $+x$ axis.
We integrate both families of characteristics backward through the saved numerical metric to the initial slice, where the exact Schwarzschild solution assigns Kruskal null labels $U$ and $V$.
These are compactified to $\bar U$ and $\bar V$ with the compactifying function $f(z)=\operatorname{sgn}(z)\arctan[\log(1+|z|)/8]$. The diagram coordinates are defined as $T,X = (\bar U\pm \bar V)/2$. Note that only the labels of the initial slice use the analytic solution, every subsequent one is calculated from the time evolution.

Figure~\ref{fig:slices} shows the result through $20M_0$ at our highest resolution $N=24$.
Three features are visible.
First, the slices advance everywhere in the exterior and remain spacelike while steepening toward the outgoing null direction as they approach $\scri$, but the gridpoint $r=1$ stays at $\scri$ throughout.
Second, in the strong field regime the slices peel away from the bifurcation surface within a few $M_0$: curves of constant compact radius inside $r\simeq0.04$ bend toward and through the horizon, so that grid points initially on the far side of the throat end up inside the black hole~\cite{Brown:2007tb}.
The black hole interior thus loses contact with the second asymptotic end of the initial data, and settles toward a trumpet geometry such that the slice ends on a surface of finite areal radius inside the horizon~\cite{Hannam:2006vv,Hannam:2008sg,Baumgarte:2007ht,Dennison:2014sma} (as expected for a moving-puncture gauge).
Third, the apparent horizon found on each slice lies on a line of constant Kruskal $U$, the location of the event horizon of the Schwarzschild solution.
The kink of the slices at $r\simeq0.85$ marks the blend between the inner moving-puncture gauge and the outer hyperboloidal gauge ($0.766\le r\le0.874$). Note that this feature follows from our choice of conformal factor $\Omega$.

\begin{widefigure}
\includegraphics[width=.96\linewidth]{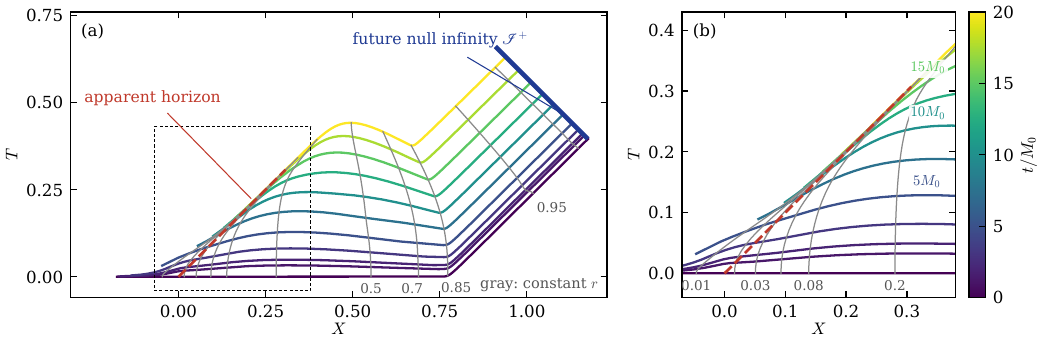}
\caption{Gauge evolution of a single black hole on a Penrose diagram.
Colored curves are slices of constant numerical time from $t=0$ to $20M_0$ along the $+x$ direction, reconstructed from the evolved metric by tracing radial null characteristics back to the initial wormhole slice, where Kruskal null labels are known analytically.
Gray curves show points of constant compactified radius $r$, the red dashed curve is the apparent horizon, and the thick blue line is $\scri$ ($r=1$).
Panel (b) zooms in to the dashed region of panel (a) around the horizon.
The slices leave the bifurcation surface and penetrate the horizon within a few $M_0$ while remaining attached to $\scri$, and inner grid points fall through the horizon.}\label{fig:slices}
\end{widefigure}

\subsection{Convergence of the constraints}\label{sec:current-campaign}
To establish convergence, we evolve the same initial data with $N=12$, $16$, and $24$, and compare the three resolutions at $t=20M_0$.
To resolve the radial dependence of the constraint violations we divide the grid into thin bands of compactified radius $r$, and compute in each band the root mean square of each constraint over all grid points of the band, weighted by the coordinate volume element of the compactified grid.
Figure~\ref{fig:single-hole-convergence}(b) shows the resulting profiles of the Hamiltonian and momentum constraints from the puncture region to $\scri$.
In this compactified coordinate, the apparent horizon settles at around $r=0.035$.
The constraints decrease with resolution at every radius outside the horizon, up to and including the last band next to $\scri$.
The largest violations in the exterior are at $0.1\lesssim r\lesssim0.25$, the region dominated by the initial gauge adjustment near the black hole, and at $0.84\lesssim r\lesssim0.955$, the outer part of the gauge blend and the shift-restoring layer beyond it.

For a quantitative measure we use the exterior $L^2$ norm of Sec.~\ref{sec:diagnostics}, written $\|C\|_2$, in units of $M_0$, and the order of convergence between resolutions $N_1<N_2$,
\begin{equation}
 p_C=\frac{\log[\|C\|_2(N_1)/\|C\|_2(N_2)]}
                {\log(N_2/N_1)}.
\end{equation}
Figure~\ref{fig:single-hole-convergence}(a) shows the norms over the entire horizon exterior at $t=20M_0$.
Between the two finest resolutions the order of convergence of all four constraints is between $3.6$ and $3.8$.
This is consistent with our fourth-order spatial finite-difference scheme and fourth-order Runge--Kutta integrator in time.

\begin{widefigure}
\includegraphics[width=\linewidth]{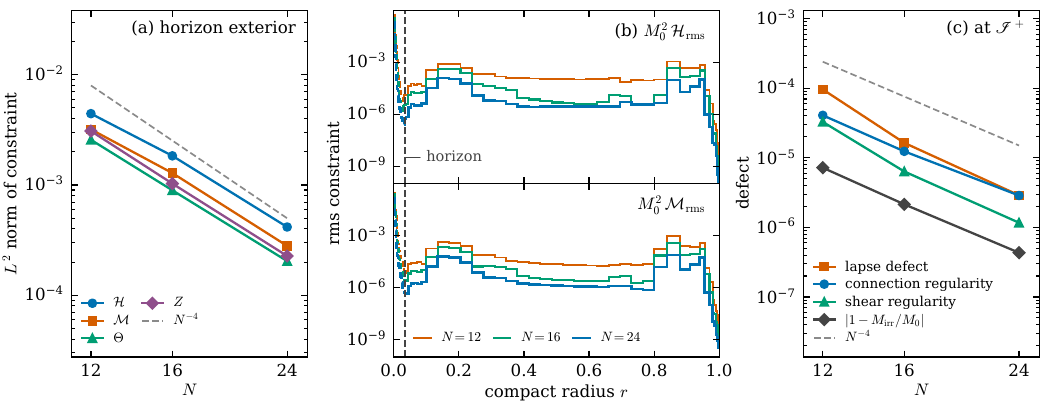}
\caption{Convergence of the single black hole at $t=20M_0$ for $N=12$, $16$, and $24$.
(a) $L^2$ norms over the horizon exterior of the Hamiltonian constraint $\mathcal H$, the momentum constraint $\mathcal M$, $\Theta$, and $Z$, in units of $M_0$.
(b) Root-mean-square Hamiltonian and momentum constraints in bands of compactified radius $r$, from the puncture to $\scri$ at $r=1$.
The vertical dashed line marks the apparent horizon.
The constraints converge at all radii outside the horizon.
(c) Consistency at $\scri$: maxima over $18\le t/M_0\le20$ of the lapse defect, the regularity defects of the conformal connection functions and of the shear on $\scri$, and the error of the horizon mass.
Dashed lines in (a) and (c) indicate fourth-order decay.
}\label{fig:single-hole-convergence}
\end{widefigure}

\subsection{Regularity and consistency at null infinity}\label{sec:scri-regularity}
The constraints measure the consistency of the solution with the Einstein equations, but not the compatibility of the values imposed at $\scri$ with the bulk evolution.
That compatibility is measured by the defects of the boundary system defined in Sec.~\ref{sec:scri-closure}, namely the lapse defect and the regularity defects of the conformal connection functions and of the shear, $\mathcal C_{\Abar,ij}$.
Figure~\ref{fig:single-hole-convergence}(c) shows their maxima over the surface and over the last $2M_0$ of the compared interval at the three resolutions.
All three defects, as well as the error of the horizon mass, converge at close to fourth order.
The surface at $\scri$ therefore remains regular, and the imposed boundary values become consistent with the bulk evolution at close to fourth order.

\section{Binary black hole merger}\label{sec:binary}

Next we evolve an equal-mass binary with dimensionless spins $\chi=0.5$ aligned along $z$.
The black holes are initially separated along $x$ by $6M_0$ in the seed coordinates, with zero radial momentum and small, opposite transverse momenta that give a nearly head-on plunge.
We solve the constraints on a hyperboloidal slice containing both punctures, as described in Appendix~\ref{app:initial-data} (see also Refs.~\cite{Buchman:2009ew,Schinkel:2013zm} for earlier hyperboloidal black hole data).
We follow the system through merger and ringdown at three block resolutions, $N=12$, $16$, and $24$.

\subsection{Plunge and merger}\label{sec:plunge}

The puncture trajectories bend as the black holes approach one another [Fig.~\ref{fig:trajectory}(a)].
Early in the plunge, the individual horizons grow in coordinate size as the slices evolve away from the wormhole throats, as in the single-hole evolution of Sec.~\ref{sec:penrose}.
Their masses and spins remain nearly constant until shortly before merger [Fig.~\ref{fig:trajectory}(b),(c)].
A common apparent horizon forms at $t=23.3M_0$ and settles down to a remnant with mass $M_f=0.9605M_0$ and dimensionless spin $\chi_f=0.302$.
The difference from $M_0$ is dominated by the binding energy of the initial configuration.

\begin{widefigure}
\includegraphics[width=\linewidth]{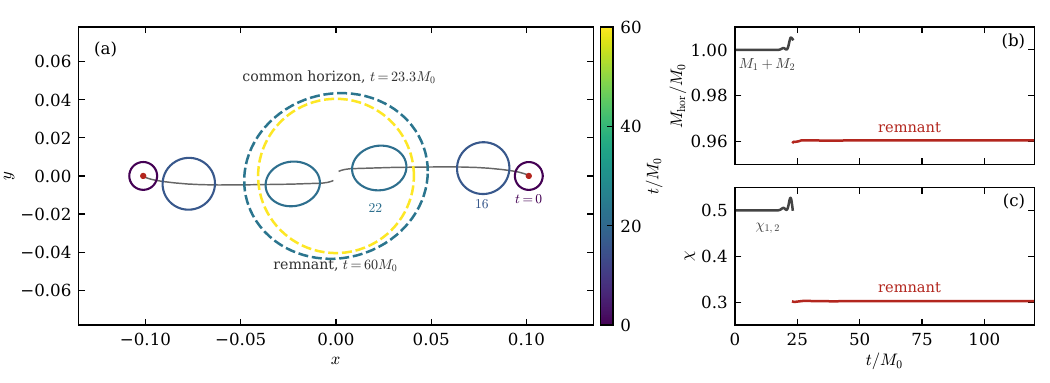}
\caption{Plunge and merger of the equal-mass, $\chi=0.5$ binary at $N=24$.
(a) Puncture trajectories in the equatorial plane (gray) and cross-sections of the apparent horizons at selected times, colored by time: individual horizons (solid) until the common horizon (dashed) forms.
Coordinates are the compact grid coordinates, in which $\scri$ lies at $r=1$; red dots mark the initial puncture positions.
(b) Christodoulou mass of the horizons: the sum of the two individual masses before merger and the mass of the common horizon afterwards.
(c) Dimensionless spin of the individual horizons and of the remnant.}\label{fig:trajectory}
\end{widefigure}

\subsection{Radiation at null infinity}\label{sec:early}

We extract the Bondi news directly from the curvature of the conformally rescaled metric at $\scri$.
On each cut with numerical metric $q_{AB}$, we fix a Bondi frame by determining the (extra) conformal factor $\omega$ such that $\omega^2q_{AB}$ has unit Gaussian curvature, or equivalently that $\widehat{g}_{ab}=(\omega \Omega)^2 g_{ab}$ induces a round sphere at the cut of $\scri$.
We fix the remaining $\ell=1$ freedom by transport along the generators of $\scri$ from the initial cut.
In the resulting inertial frame, we compute the news as
\begin{equation}
 N=-\widehat{R}_{ab} m^a m^b =\sum_{\ell, m}N^{\ell m}\,{}_{-2}Y_{\ell m},
\end{equation}
where $u$ is the Bondi time measured from the initial cut, $\widehat{R}$ is the Ricci tensor associated to $\widehat{g}$, and the dyad elements $m^a$ are tangent to the cut of $\scri$ and normalized with respect to $\widehat{g}_{ab}$. 
Note that Bondi time $u$ at $\scri$ runs ahead of $t$, and thus the end of our evolution is at $t=120M_0$ and $u\simeq136M_0$.

The dominant signal is the axisymmetric quadrupole $N^{20}$, as expected for a nearly head-on collision viewed in this basis [Fig.~\ref{fig:news}].
The burst at merger is followed by a damped oscillation that decays to zero.
The spins and the small orbital angular momentum also excite nonaxisymmetric radiation, most clearly seen in $N^{21}$.
The sharp early pulse at $u\simeq10M_0$, most visible in $N^{22}$, is junk radiation from the initial data.
Integrating the energy flux at $\scri$ gives a total radiated energy of $7.0\times10^{-4}M_0$ at the finest resolution.

\begin{widefigure}
\includegraphics[width=\linewidth]{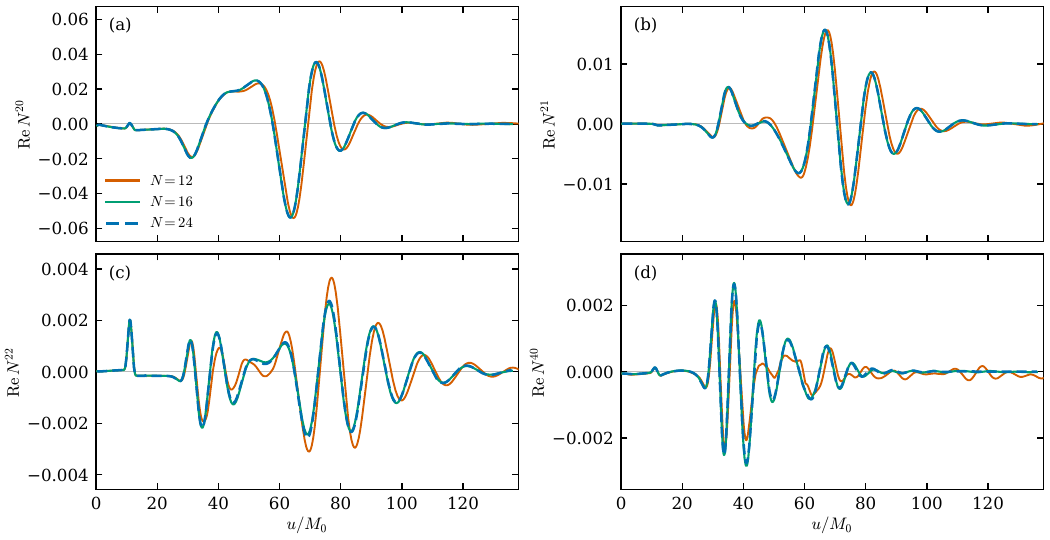}
\caption{Bondi news of the equal-mass, $\chi=0.5$ binary read at $\scri$, against Bondi time $u$: real parts of the modes (a) $N^{20}$, (b) $N^{21}$, (c) $N^{22}$, and (d) $N^{40}$ at the resolutions $N$ indicated; the finest resolution is dashed.}\label{fig:news}
\end{widefigure}

\subsection{Convergence}\label{sec:convergence}

We compare the news at common Bondi times without adjusting the phase between resolutions.
From the plunge through ringdown ($5\le u/M_0\le120$), the root-mean-square difference between the two finest resolutions is $0.2\%$ of the peak amplitude for $N^{20}$ and $N^{21}$, and between $1\%$ and $4\%$ for the other modes shown in Fig.~\ref{fig:news} and for the strongest modes at each $\ell\le8$.
The differences decrease under refinement in every mode, in particular they fall by a factor of more than $40$ between the coarsest and finest resolutions for the modes $3\le\ell\le8$. Note that since these factors exceed the value $2.7$ expected at fourth order, which indicates that the coarsest resolution lies outside the convergent regime, we do not infer an order from these three resolutions.
Modes with peak amplitude below about $5\times10^{-5}$ are comparable to the difference between the two finest resolutions and are not resolved.

We also check the Bondi balance laws, comparing the Bondi energy and angular momentum of the initial data with the sum of the remnant horizon values and the fluxes integrated at $\scri$.
At the finest resolution the balance is violated by $9\times10^{-5}M_0$ in energy and $1.1\times10^{-4}M_0^2$ in angular momentum.
The angular momentum violation decreases at between third and fourth order across the three resolutions, and the energy violation at about order $2.6$ between the two finest.

The constraints decrease with resolution throughout the horizon exterior, including during merger [Fig.~\ref{fig:binary-histories}(a)--(c)].
Between the two finest resolutions, the time-averaged $L^2$ norms of the Hamiltonian constraint, the momentum constraint, and $\Theta$ converge at orders between $3.2$ and $3.5$ over $10\le t/M_0\le120$.
At $\scri$, the lapse, connection, and shear defects defined in Sec.~\ref{sec:scri-closure} remain bounded through ringdown, and their surface maxima decrease at close to fourth order [Fig.~\ref{fig:binary-histories}(d)--(f)].

\begin{widefigure}
\includegraphics[width=\linewidth]{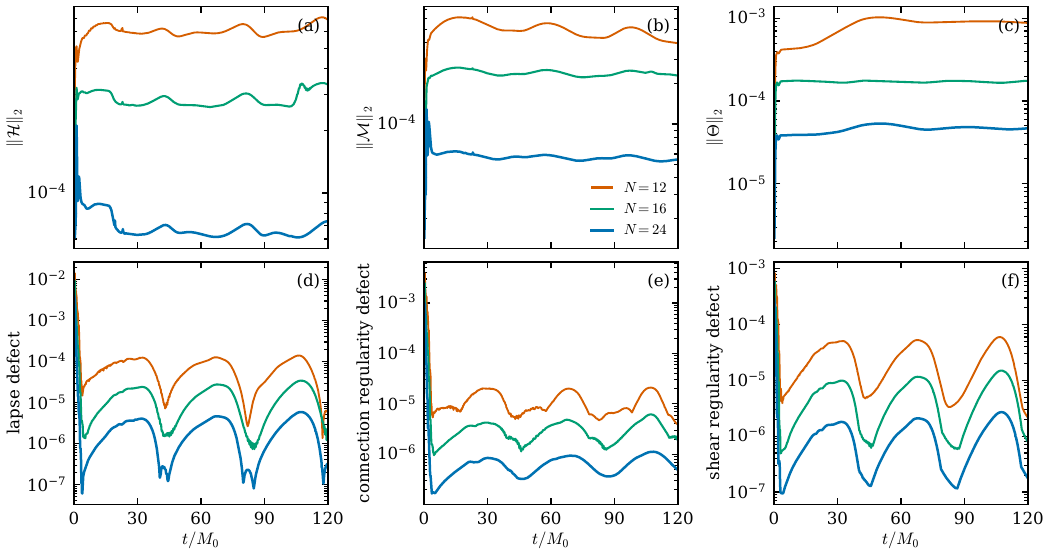}
\caption{Convergence of the constraints and of the consistency conditions at $\scri$ for the binary.
(a)--(c) $L^2$ norms over the horizon exterior of the Hamiltonian constraint, the momentum constraint, and $\Theta$, against time, at three resolutions.
(d)--(f) Lapse defect, connection regularity defect, and shear regularity defect on $\scri$ (maxima over the surface).}\label{fig:binary-histories}
\end{widefigure}

\subsection{Calibration to the superrest frame of the remnant}\label{sec:bms}

The initial cut fixes an inertial frame for the news, but its constant-$u$ cuts can be supertranslated relative to the shear-free cuts of the stationary remnant.
A comparison with a waveform expressed in the remnant frame therefore requires fixing the Bondi--Metzner--Sachs freedom~\cite{Bondi:1962px,Sachs:1962wk,Sachs:1962zza,Mitman:2021xkq,MaganaZertuche:2021syq}.
In general the map to the superrest frame is determined from the asymptotic charges~\cite{Dray:1984rfa,Flanagan:2015pxa}, including the proper supermomentum~\cite{Moreschi:1988pc,Moreschi:1998mw,Dain:2000lij}.
For this symmetric binary the remnant is at rest in the initial frame to the accuracy of the data.
We therefore fit only the $\ell\ge2$ supertranslation, using the late-time shear to determine the cuts~\cite{Mitman:2022kwt,Mitman:2024uss}.

We read off the strain $h=2\sigma$ directly from the shear $\sigma=m^am^b\nabla_a\nabla_b u$ on each Bondi cut, using the same dyad $m^a$ as for the news.
This gives the constant part of the strain as well as its time dependence, and we check independently that $\partial_u h$ reproduces the quadrupole mode of the news to within $0.3\%$.
For a stationary remnant at rest, the superrest condition requires the electric part of the late-time shear to vanish.
We choose a supertranslation $\alpha$ to remove its mean over the late-ringdown window $115\le u/M_0\le130$ shown in Fig.~\ref{fig:superrest}(a), then apply the same transformation to the entire waveform~\cite{Boyle:2015nqa}.

In the initial frame, $h^{20}$ settles to a constant after ringdown, but that constant changes by about $0.05M_0$ between the two finest resolutions.
By comparison, the nonlinear memory inferred from the measured energy flux is only $1.2\times10^{-3}M_0$ in this mode.
The late time offset is thus dominated by truncation error, and memory effects are unresolved at these resolutions.
The fitted supertranslation decreases in magnitude with refinement and is consistent with zero within this uncertainty.
At the finest resolution it removes the late-time electric offset in the strain while changing the news modes by less than $10^{-5}$ [Fig.~\ref{fig:superrest}].

\begin{widefigure}
\includegraphics[width=\linewidth]{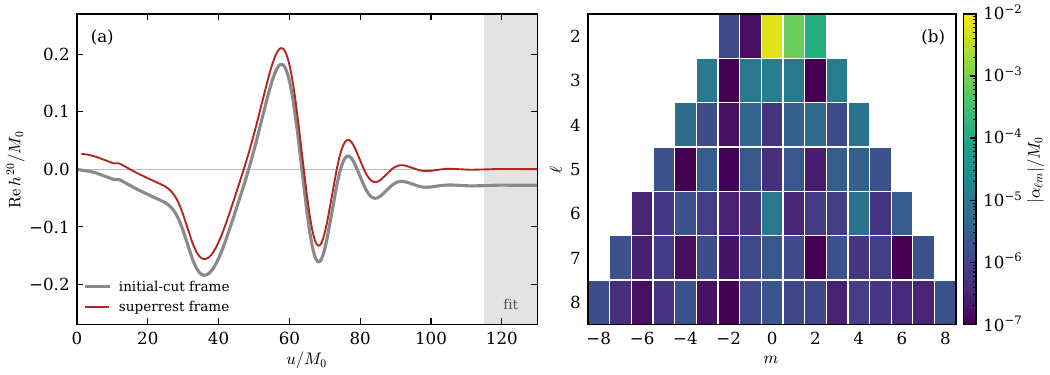}
\caption{Strain at $\scri$ and the map to the superrest frame of the remnant for the $\chi=0.5$ binary.
(a) Real part of the strain mode $h^{20}$ at $N=24$ in the frame of the initial cut and in the superrest frame; the shaded band is the fitting window ($115\le u/M_0\le130$).
(b) Magnitudes of the fitted supertranslation modes $\alpha_{\ell m}$ at $N=24$ in the basis of real harmonics about the polar axis, with $m>0$ ($m<0$) the cosine (sine) components.}\label{fig:superrest}
\end{widefigure}

\section{Discussion}\label{sec:discussion}
We have evolved single and binary black holes on compactified hyperboloidal slices extending from the punctures to future null infinity.
A moving-puncture gauge near the black holes has been joined with a hyperboloidal gauge in the far zone, and we evolve $\scri$ as the outer boundary of our grid, on which we directly extract the waveform and Bondi quantities.
In contrast, Ref.~\cite{Vano-Vinuales:2026izp} uses a staggered grid and reach $\scri$ through extrapolation.
For a single black hole, the Penrose-diagram reconstruction shows how the two ends of the slice evolve together.
The slice leaves the bifurcation sphere within a few $M_0$, penetrates the horizon, and approaches a trumpet near the black hole while its outer end advances along $\scri$.
The constraints converge in the horizon exterior, and the lapse and regularity defects at $\scri$ decrease at close to fourth order.

For the spinning, nearly head-on binary, we read off the Bondi news directly at $\scri$ through plunge, merger, and ringdown.
The constraints and $\scri$ defects decrease under refinement even during merger.
The shear on the same cuts also gives us the strain data, including the late-time offset that is needed to find the supertranslation into the remnant frame.
For the present binary evolution, the difference in that offset between the two finest resolutions exceeds the nonlinear memory that could be inferred from the energy flux, and since the fitted supertranslation is approximately zero up to this uncertainty, resolving memory effects will require greater accuracy in the late time strain.

Quasicircular inspirals will better test the gauge over longer evolutions as the punctures orbit.
Comparing the waveform at $\scri$ with Cauchy-characteristic extraction from the same evolution would test the extraction through merger and the recovery of memory~\cite{Mitman:2020bjf,Mitman:2024uss}.
Expressing the ringdown in the remnant frame also permits a direct comparison with quasinormal-mode predictions~\cite{MaganaZertuche:2021syq,PanossoMacedo:2024nkw}.
Such accuracy tests matter for both present ~\cite{LIGOScientific:2014pky,VIRGO:2014yos,KAGRA:2020tym} and future detectors~\cite{LISA:2017pwj,Punturo:2010zz,Reitze:2019iox}, as waveform errors can bias source parameters inferred from sufficiently loud signals~\cite{Purrer:2019jcp}.

\begin{acknowledgments}
We thank Frans Pretorius, James Stone, David Radice, and Alan Tsz Lok Lam for many discussions, Oliver Steppohn for the apparent-horizon finder, and Chau Truong for discussions of the telegrapher lapse condition. J.Ö. is in particular grateful to István Rácz and Károly Csukás for long discussions.
This research used resources of the Argonne Leadership Computing Facility, a U.S.
Department of Energy (DOE) Office of Science user facility at Argonne National Laboratory, through an Innovative and Novel Computational Impact on Theory and Experiment (INCITE) award on the project CompactBinaryMerger.
The authors acknowledge the Texas Advanced Computing Center (TACC) at The University of Texas at Austin for providing computational resources on Horizon through the Leadership Resource Allocation PHY26012, supported by the U.S.
National Science Foundation.
Early tests were performed on the Stellar-AI and Della clusters of Princeton Research Computing.
H.Z.\ acknowledges support from the Harold W.\ Dodds Fellowship of Princeton University.
We acknowledge the use of Fable 5.2 and Opus 5.5 (Anthropic), Astra 6 and 6.2 (OpenAI), and Gemini models (Google) in accelerating the formalization of the authors' ideas, subsequent coding, and testing.
The ideas remain the authors' own, and the authors take full responsibility for the scientific content of this manuscript.
\end{acknowledgments}

\appendix
\section{Geometric evolution equations}\label{app:geometry}
We write each bulk evolution equation in terms of its regular part $R_U$ and pole numerator $S_U$,
\begin{equation}\partial_tU=R_U+S_U/\Omega,\qquad \Omega>0.\label{eq:split}\end{equation}
At $\scri$ the quotient is evaluated by the radial limit as described in Sec.~\ref{sec:scri-closure}.
We first give the geometric equations and then specify the damping terms and the corrections that recover the Cartesian Z4c equations near the punctures.
Barred derivatives and curvatures are formed from $\bar\gamma_{ij}$ and tilded quantities from $\tg_{ij}$.
We use the abbreviations

\begin{gather}
 \nu_\Omega=-\frac{\beta^i\partial_i\Omega}{\abar },\quad
 G=\bar\gamma^{ij}\Omega_i\Omega_j,\nonumber\\
 L_\Omega=\bar\Delta\Omega,\quad L_{\abar} =\bar\Delta \abar ,\nonumber\\
 C_{\abar \Omega}=\bar\gamma^{ij}\abar _i\Omega_j,\quad \Abar ^2=\Abar _{ij}\Abar ^{ij},\\
 \mathcal B_{ij}(X)=X_{kj}\partial_i\beta^k+X_{ik}\partial_j\beta^k
\nonumber\\ {}-\tfrac23X_{ij}\partial_k\beta^k,
\end{gather}
with indices on $\Abar $ and $Z$ raised using $\tg ^{ij}$, and subscript indices on scalar fields denoting partial derivatives (e.g., $\Omega_i=\partial_i\Omega$).
The resulting equations are
\begin{widetext}
\begin{align}
 \Dzero\cbar&=-\tfrac23\cbar\partial_i\beta^i+\frac{2\abar \cbar}{3\Omega}(K-3\nu_\Omega),\\
 \Dzero \tg _{ij}&=-2\abar \Abar _{ij}+\mathcal B_{ij}(\tg ),\\
 \Dzero \Khat &=\Omega(\abar \Abar ^2-L_{\abar} )+3C_{\abar \Omega}+\abar L_\Omega
 +\frac{\abar }{\Omega}\left[\frac{K^2}{3}-3G+\kappa_1(1-\kappa_2)\Theta\right],\\
 \Dzero\Theta&=\frac{\Omega \abar }{2}\left(\bar R-\Abar ^2+2\cbar\widetilde D_iZ^i\right)
 +2\abar L_\Omega
 +\frac{\abar }{\Omega}\left[\frac{K^2}{3}-3G-(3\nu_\Omega+\kappa_1(2+\kappa_2))\Theta\right],\\
 \Dzero \Abar _{ij}&=\left\{\cbar[-\bar D_i\bar D_j \abar
             +\abar (\bar R_{ij}+\bar D_iZ_j+\bar D_jZ_i)]\right\}^{\TF}
 -2\abar \Abar _i{}^k\Abar _{kj}+\mathcal B_{ij}(\Abar )\nonumber\\
 &\quad+\frac1\Omega\left\{
  [2\abar \cbar(\bar D_i\bar D_j\Omega+Z_i\Omega_j+Z_j\Omega_i)]^{\TF}
  +\abar \Abar _{ij}(K-\nu_\Omega)\right\},\\
 \Dzero\tilde\Gamma^i&=\tfrac23\tilde\Gamma^i\partial_j\beta^j
 -\widehat\Gamma^j\partial_j\beta^i-2\Abar ^{ij}\abar _j
 -3\abar \Abar ^{ij}\cbar_j/\cbar+2\abar \widetilde\Gamma^i{}_{jk}\Abar ^{jk}
 +\tg ^{jk}\partial_j\partial_k\beta^i+\tfrac13\tg ^{ij}\partial_j\partial_k\beta^k\nonumber\\
 &\quad+\frac1\Omega\left[-\abar (\tfrac43K+2\kappa_1)Z^i
 -\tfrac23\abar \tg ^{ij}(2\Khat _j+\Theta_j)-4\abar \Abar ^{ij}\Omega_j\right],\label{eq:lambda}
\end{align}
\end{widetext}

where $\Dzero=\partial_t-\beta^k\partial_k$ is the advective time derivative.

\subsection{Damping and Cartesian-core corrections}
We supplement these equations with constraint damping of the Z4 type~\cite{Gundlach:2005eh,Weyhausen:2011cg} and corrections on the inner plateau.
Let $s(r)$ be the inner gauge weight defined below, $A_0=(1+r^2)/2$, $\delta=s(8A_0-\kappa_1\abar )$, $d=\kappa_1\abar +\delta$, and $d_*=\abar (0.01/M_0)$.
In the exterior we set $\kappa_1=4$, $\kappa_2=-0.99$.
The damping corrections to the pole numerators in \eqref{eq:split} are
\begin{align}
 \Delta S^{\rm damp}_{\Khat} &=[\delta(1-\kappa_2)+s\{d_*-d(1-\kappa_2)\}]\Theta,\\
 \Delta S^{\rm damp}_\Theta&=[3\abar \nu_\Omega-\delta(2+\kappa_2)+s\{d(2+\kappa_2)-2d_*\}]\Theta,\\
 \Delta S^{\rm damp}_{\tilde\Gamma^i}&=[-\delta+s(d-2d_*)](\tilde\Gamma^i-\widehat\Gamma^i).
\end{align}
The term proportional to $\nu_\Omega\Theta$ in $\Delta S^{\rm damp}_\Theta$ cancels the corresponding term in the $\Theta$ evolution.

To recover the Cartesian Z4c equations in the core even when the connection constraint is violated, we retain terms proportional to the connection residual and its derivatives.
Writing $\Delta^i=\tilde\Gamma^i-\widehat\Gamma^i$ and
\begin{equation}\begin{gathered}
 E_{ij}=\tfrac12(\tg _{ki}\partial_j\Delta^k+\tg _{kj}\partial_i\Delta^k),\\
 T_{ij}=\abar \cbar[E_{ij}-(\bar D_iZ_j+\bar D_jZ_i)].
\end{gathered}\end{equation}
The Cartesian-core additions are
\begin{align}
 \Delta R^{\rm core}_{\Abar _{ij}}&=sT_{ij}^{\TF},\nonumber\\
 \Delta S^{\rm core}_{\Abar _{ij}}&=-2s\abar \cbar(Z_i\Omega_j+Z_j\Omega_i)^{\TF},\\
 \Delta R^{\rm core}_\Theta&=\tfrac12s\Omega \abar \cbar(\tg ^{ij}E_{ij}-2\widetilde D_iZ^i),\nonumber\\
 \Delta R^{\rm core}_{\tilde\Gamma^i}&=-\tfrac23s\Delta^i\partial_j\beta^j,\\
 \Delta S^{\rm core}_{\tilde\Gamma^i}&=\tfrac23s\abar K\Delta^i.
\end{align}
On the constant-$\Omega$ inner plateau these recover the mapped central Cartesian Z4c form, including off-constraint terms.
The weight $s$ turns off these corrections before $\scri$, and the differential constraints can evolve freely.

Near the punctures we bound the conformal factor used in the geometric coefficients by substituting
\begin{equation}
 \cbar_{\rm coeff}=\cbar+s\left[\max\!\left(\cbar,\frac{k^2\,10^{-5}}{\Omega^2}\right)-\cbar\right]
\end{equation}
for $\cbar$ in those coefficients.
Spatial derivatives still act on the evolved field, whose floor is given in Appendix~\ref{app:discrete}.

\section{Gauge equations and connection to the outer region}\label{app:gauge}
We blend the complete gauge right-hand sides across the radial interval from $a_g$ to $b_g$,
\begin{equation}\begin{gathered}
 F_{\rm gauge}=sF_{\rm inner}+(1-s)F_{\rm outer}+F_{\rm prescribed},\\
 s=S_9\!\left(\frac{b_g-r}{b_g-a_g}\right),
\end{gathered}\end{equation}
where we use $a_g=r_0+0.35(1-r_0)\approx0.766$, $b_g=r_0+0.65(1-r_0)\approx0.874$, and
$S_9(z)=126z^5-420z^6+540z^7-315z^8+70z^9$, clamped outside $[0,1]$.

\subsection{Inner lapse and shift}
In compact coordinates, with $\cbar_g=\max(\Omega^2\cbar,k^2 10^{-5})$,
\begin{align}
 \Dzero \abar \big|_{\rm inner}&=-\frac{\abar }{\Omega}\beta^i\Omega_i-2\abar \Khat
                    \nonumber\\ &\quad+\Omega\cbar_g \tg ^{ij}\partial_iB_j,\\
 \Dzero B_i\big|_{\rm inner}&=\frac{\kappa\partial_i(\abar /\Omega)-B_i}{\tau},\\
 \Dzero\beta^i\big|_{\rm inner}&=k^2\tilde\Gamma^i-\eta\beta^i,
 \nonumber\\ &\tau=0.1M_0,\quad\kappa=0.2M_0,\quad\eta=2/M_0.
\end{align}
On the constant-$\Omega$ plateau the mapping to reference Cartesian variables is
\begin{equation}\begin{gathered}
 \abar =\Omega_0\alpha_C,\quad \cbar=k^2\chi_C/\Omega_0^2,\\
 \beta^i=k\beta_C^i,\quad\tilde\Gamma^i=\tilde\Gamma_C^i/k,\\ B_i=B_{C i}/k,\quad
 \Abar _{ij}=\tilde A_{Cij}/\Omega_0.
\end{gathered}\end{equation}
It gives
\begin{equation}\begin{aligned}
 \Dzero\alpha_C&=-2\alpha_C\Khat \\ &\quad+\max(\chi_C,10^{-5})\tg ^{ij}\partial_{X^i}B_{Cj},\\
 \Dzero B_{Ci}&=(\kappa\partial_{X^i}\alpha_C-B_{Ci})/\tau,\\
 \Dzero\beta_C^i&=\tilde\Gamma_C^i-\eta\beta_C^i.
\end{aligned}\end{equation}
The inner shift thus takes the Gamma-driver form.
In the telegrapher lapse condition, $B_{Ci}$ relaxes toward $\kappa\partial_{X^i}\alpha_C$ on the timescale $\tau$, and its divergence enters the lapse equation~\cite{Zhu:2026mhn,ZhuTruongInPrep}.

\subsection{Outer gauge and prescribed sources}
Define $F=\abar ^2+4\Omega^2\abar $, $\mu=\tfrac32\cbar F$, $\xi=0.25+2(1-r^2)^4$, and
$c(r)=H_8((r-a_g)/(r_c-a_g))$, $r_c=r_0+0.85(1-r_0)$, where
$H_8(z)=z^8/[z^8+(1-z)^8]$ is clamped outside $[0,1]$.
The outer equations are
\begin{align}
 \Dzero \abar \big|_{\rm outer}
 &=r^2+\frac{1}{\Omega}\bigl[-F(\Khat +3)-2\xi \abar (\abar -A_0)\nonumber\\
 &\quad+16\Omega^4r^2(\abar -A_0)/A_0+x_i(\abar \beta^i+A_0x^i)\bigr],\label{eq:outer_lapse}\\
 \Dzero\beta^i\big|_{\rm outer}&=-x^i+\mu \Upsilon^i-\frac{4c(r)(\beta^i+x^i)}{\Omega},\label{eq:outer_shift}\\
 \Dzero B_i\big|_{\rm outer}&=-B_i/0.02.
\end{align}
The outer slicing condition couples the lapse to $\Khat$ and the shift.
To keep the reference slice stationary under the outer gauge, we add the prescribed sources
\begin{equation}\begin{aligned}
 F_{{\rm prescribed},\abar }&=L_0(r)\\ &\quad+[L_1(r)+L_2(r)(\abar -\abar _*(r))]\\ &\qquad(\abar -\abar _*(r)),\\
 F_{{\rm prescribed},\beta^i}&=S_0(r)x^i.
\end{aligned}\end{equation}
We evaluate the coefficients once on the stationary reference slice.
Each contains $1-s$ and vanishes on the inner plateau.
Explicitly, for reference fields $R(r)$, $K_*(r)$, and the radial trace-free curvature component $\Abar _{r,*}(r)=n^in^j\Abar _{ij,*}$ in the conformal frame $\Omega_L=(1-r^2)/2$, set
\begin{gather}
 S_*=-K_*/3+\Omega_L \Abar _{r,*}/2,\nonumber\\
 S_{*,R}=-\frac{3\Omega_L \Abar _{r,*}}{2R},\nonumber\\
 \alpha_*^{\rm phys}=\sqrt{1-2M_0/R+R^2S_*^2},\nonumber\\ \abar _*=\Omega\alpha_*^{\rm phys},\\
 N_*=-F_*(K_*+3)-2\xi \abar _*(\abar _*-A_0)
\nonumber\\ {}+16\Omega^4r^2(\abar _*-A_0)/A_0+r^2(A_0-S_*\abar _*),
\end{gather}
where $F_*=\abar _*^2+4\Omega^2\abar _*$.
For $r>a_g$ and $r<1$,
\begin{align}
 L_0&=-(1-s)[r^2-S_*r \abar _*'+N_*/\Omega],\nonumber\\
 L_2&=(1-s)(K_*+3)/\Omega,\\
 L_1&=(1-s)2\xi(\abar _*-A_0)/\Omega\nonumber\\ &\quad+L_2(2\abar _*+4\Omega^2),\\
 S_0&=(1-s)[1-S_*^2-S_*R\alpha_*^{\rm phys}S_{*,R}\nonumber\\ &\quad+4c(r)(1-S_*)/\Omega].
\end{align}
At $\scri$ we use the regular endpoint values of these coefficients.

The independently evolved shift auxiliary obeys
\begin{equation}\begin{aligned}
 \partial_t\Upsilon^i&=\partial_t\tilde\Gamma^i\\ &\quad+\beta^j\partial_j(\Upsilon^i-\tilde\Gamma^i)-\eta_\Upsilon\Upsilon^i,
 \\ \eta_\Upsilon&=1.
 \label{eq:aux}
\end{aligned}\end{equation}
It follows that the difference $C^i=\Upsilon^i-\tilde\Gamma^i$ obeys $\Dzero C^i=-\eta_\Upsilon\Upsilon^i$.
Its radial advection speed is $-\beta^r>0$ at $\scri$, which is why we obtain $C^i$ there from the interior (Sec.~\ref{sec:scri-closure}).
The discrete equation for $\Upsilon^i$ includes its own dissipation and the dissipation in $\partial_t\tilde\Gamma^i$.

\section{Binary initial data}\label{app:initial-data}
The binary of Sec.~\ref{sec:binary} starts from a solution of the vacuum constraints on a hyperboloidal slice that contains both punctures and ends on $\scri$.
We use the conformal transverse-traceless decomposition~\cite{York:1973ia,Cook:2000vr} in the conformal frame of Sec.~\ref{sec:formulation}, with free data assembled from conformally curved Kerr punctures~\cite{Liu:2009al,Ruchlin:2014zva} near the holes and from the stationary reference slice toward $\scri$.
We solve the constraints once and evaluate the same spectral solution on each evolution grid.

\subsection{Decomposition}
Let $h_{ij}$ be a prescribed conformal metric with covariant derivative $D_i$ and Ricci scalar $R[h]$, and let $K$ be a prescribed mean curvature.
The physical data are
\begin{equation}\begin{gathered}
 \gamma_{ij}=\frac{\phi^4}{\Omega^2}\,h_{ij},\qquad
 K_{ij}=\frac{\Omega}{\phi^2}\,\hat A_{ij}+\frac13\gamma_{ij}K,\\
 \hat A^{ij}=M^{ij}+(\mathbb L W)^{ij},\\
 (\mathbb L W)^{ij}=D^iW^j+D^jW^i-\tfrac23h^{ij}D_kW^k,
\end{gathered}\label{eq:id-ansatz}\end{equation}
where $M^{ij}$ is a prescribed symmetric tensor, trace-free with respect to $h_{ij}$, and indices of hatted quantities are moved with $h_{ij}$.
The scalar $\phi$ is regular and positive at $\scri$: the factor $\Omega^{-2}$ in $\gamma_{ij}$ carries the compactification, and $\phi/\sqrt\Omega$ is the conformal factor of the usual puncture construction.
The unknowns are $\phi$ and $W^i$.
The Hamiltonian and momentum constraints become
\begin{align}
 &\Omega^2D^2\phi-\Omega\,D^i\Omega\,D_i\phi+C\phi
  -\frac{K^2\phi^5}{12}+\frac{\Omega^6\hat A_{ij}\hat A^{ij}}{8\phi^7}=0,\label{eq:id-ham}\\
 &D_j\hat A^{ij}-\frac{2\phi^6}{3\Omega^3}D^iK=0,\label{eq:id-mom}
\end{align}
with
\begin{equation}
 C=\tfrac34D^i\Omega D_i\Omega-\tfrac12\Omega D^2\Omega-\tfrac18\Omega^2R[h].
\end{equation}
Equation~\eqref{eq:id-ham} degenerates at $\scri$, where it reduces to a regularity condition on $\phi$, and Eq.~\eqref{eq:id-mom} is regular there because $K$ is constant in a neighborhood of $\scri$.
The four equations are solved as a coupled system without symmetry assumptions.

\subsection{Free data}
The conformal factor $\Omega(r)$ is that of Sec.~\ref{sec:formulation}.
The reference mean curvature $K_{\rm ref}(r)$ vanishes on the isotropic wormhole portion of the slice, $r\le r_0$.
It reaches its asymptotic value $-3$ for $r\ge0.97$.
We add the seed contributions to $K_{\rm ref}$ only in the interior.

Each hole $a$ contributes a Kerr seed of mass $m_a$ and dimensionless spin $\chi_a$ at rest in the quasi-isotropic puncture coordinates of Ref.~\cite{Liu:2009al}, with conformal metric $h^{(a)}_{ij}$, conformal factor $\psi_a$, trace-free extrinsic curvature $M^{(a)}_{ij}$, and mean curvature $K_a$.
The seeds are given in asymptotically Cartesian coordinates $X^i$ and are placed in the compact coordinates by $x^i=kX^i$ with the constant $k=0.1012$ of the reference slice.
They are superposed with attenuation, as in Ref.~\cite{Ruchlin:2014zva}:
\begin{equation}\begin{gathered}\label{eq:free_data}
 h_{ij}=\delta_{ij}+F_{\rm att}\sum_af_a\bigl(h^{(a)}_{ij}-\delta_{ij}\bigr),\\
 K=K_{\rm ref}+F_{\rm att}\sum_af_aK_a,\\
 M_{ij}=\bigl[F_{\rm att}\textstyle\sum_af_a(k^{-3}M^{(a)}_{ij}+h_{ik}h_{jl}B_a^{kl})\bigr]^{\rm TF}.
\end{gathered}\end{equation}
Here $F_{\rm att}(r)$ equals one for $r\le0.45$ and falls to zero at $r=0.60$ with the $C^6$ profile $1-w((r-0.45)/0.15)$, so the seed contributions vanish before $\Omega$ starts to vary.
For $r\ge0.60$ we have $h_{ij}=\delta_{ij}$ and $K=K_{\rm ref}$.
The factor $f_a$ suppresses seed $a$ at the other puncture $b$,
\begin{equation}
 f_a=\frac{\rho_b^4}{\rho_b^4+(L/d)^4\rho_a^4},
\end{equation}
with $\rho_a$ the coordinate distance to puncture $a$, $d$ the coordinate separation, and $L=0.0275$; it leaves the leading behavior of each seed at its own puncture unchanged.
The orbital momenta $P_a^i$ enter through the Bowen--York tensor~\cite{Bowen:1980yu}
\begin{equation}
 B_a^{ij}=\frac{3}{2k\rho_a^2}\left[P_a^in_a^j+P_a^jn_a^i-(\delta^{ij}-n_a^in_a^j)P_a^kn_{a\,k}\right],
\end{equation}
defined with contravariant components and the flat unit vector $n_a^i$ from the puncture, lowered with the final $h_{ij}$.
The trace in $M_{ij}$ is removed with the final $h_{ij}$, and the divergence of $M^{ij}$ includes all derivatives of $h_{ij}$ and of the attenuation functions.

\subsection{Singular parts and boundary conditions}
The singular behavior at the punctures is carried by prescribed analytic functions, and the equations are solved for the regular corrections $u$ and $w^i$:
\begin{equation}\begin{gathered}
 \phi=\phi_0+u,\qquad W^i=W^i_{\rm ref}+W^i_{\log}+w^i,\\
 \phi_0=1+F_s\left[\sqrt{\frac{\Omega}{k}}\Bigl(1+\sum_a(\psi_a-1)\Bigr)-1\right].
\end{gathered}\end{equation}
The cutoff $F_s$ is $1$ for $r\le0.60$ and vanishes for $r\ge r_0$, so that $\phi_0=1$ wherever $\Omega$ varies.
For a spinning seed, the divergence of the Bowen--York tensor in $h_{ij}$ has a leading source proportional to $\rho_a^{-2}$ near the puncture.
Note that the corresponding vector potential contains logarithmic terms of the form $P_a\log\rho_a$.
We include this term specifically in $W^i_{\log}$ with the above cutoff $F_s$, such that we are only left with a bounded correction $w^i$ that is determined numerically.
The vector $W^i_{\rm ref}$ is the radial vector potential of the reference slice, shifted by a dilation so that it vanishes identically for $r\le r_0$, and at $\scri$ it is a conformal Killing vector of the flat metric.
Note that this partitioning of the fields preserves the sources and metric in Eqs.~\eqref{eq:id-ham} and~\eqref{eq:id-mom} up to each puncture.

At the punctures the corrections are required to be bounded and single valued. We impose this in the lowest azimuthal modes of $w^i$, through their expansion coefficients.
At $\scri$ we impose $w^i=0$.
In the outermost radial region, $\phi$ is written as $\phi=1+\Omega^3\varpi$, from which it follows that the limit of Eq.~\eqref{eq:id-ham} at $\Omega=0$ gives the regularity condition
\begin{equation}
 \partial_r\varpi+3\varpi=0\quad\text{at } r=1,
\end{equation}
which replaces a boundary condition for $\phi$.

\subsection{Numerical solution}
We solve the constraints pseudospectrally on a multidomain grid. In the interior, we use a prolate spheroidal patch with foci at each puncture~\cite{Ansorg:2004ds}, while in the exterior we use overlapping concentric spherical shells all the way to $\scri$.
We use Fourier and Chebyshev expansions on the interior patch, and radial Chebyshev expansions with spherical harmonics on the exterior shells.
Since the shell boundaries are by construction consistent with the transitions in the prescribed data conformal factor, the fields used in the construction are smooth within each domain.
On each overlapping region we exchange Dirichlet data and match both the function values and normal derivative values between the neighboring shells.
We use Newton--Krylov iteration (with preconditioning in each angular mode done by the flat Laplacian) to reduce the maximum residual of the conformally rescaled equations to $7\times10^{-9}$ for the binary considered here.
The solution is then spectrally evaluated on every evolution grid section, including gridpoints on $\scri$, and in the interior overlap we smoothly blend the two representations.

\subsection{Evolved variables and initial gauge}
The evolved fields introduced in Sec.~\ref{sec:formulation} follow from Eq.~\eqref{eq:id-ansatz}. In particular, with $h=\det h_{ij}$,
\begin{equation}\begin{gathered}
 \tg_{ij}=h^{-1/3}h_{ij},\qquad
 \cbar=\frac{1}{\phi^4h^{1/3}},\\
 \Abar_{ij}=\frac{\Omega^2}{\phi^6h^{1/3}}\hat A_{ij},\qquad
 \Khat=K,\qquad\Theta=0,\\
 \tilde\Gamma^i=-\partial_j\tg^{ij}.
\end{gathered}\end{equation}
The initial lapse is precollapsed at the punctures,
\begin{equation}
 \abar=\frac{\Omega^2}{k\phi^2},
\end{equation}
which reduces to the single black hole value $\Omega_0/\psi^2$ of Sec.~\ref{sec:single-hole} for one puncture, and is smoothly blended to the lapse of the reference slice over $0.45<r<0.60$ with the profile of $F_{\rm att}$ introduced in \eqref{eq:free_data}.
The initial shift is that of the reference slice.
The auxiliary gauge fields start from $B_i=0$ and $\Upsilon^i=\tilde\Gamma^i$.

\subsection{Parameters and quality of the data}
The punctures are at $x=\pm0.1012$ on the $x$ axis, a separation of $6M_0$ in the asymptotically Cartesian seed coordinates, with momenta $P^y=\pm0.005M_0$ and no radial momentum.
We specify the binary by its horizon masses and spins, which differ from the Kerr seed parameters after the constraints are solved.
We use a secant iteration to target an Christodoulou mass of $M_0/2$ and a dimensionless spin of $0.5$ on each apparent horizon.
The resulting seed parameters are $m_a=0.48733M_0$ and $\chi_a=0.52633$.
The horizons have masses $0.49997M_0$ and spins $0.50005$ along $z$, with transverse components below $10^{-14}$.

We check the spectral solution using the fourth-order finite differences of the evolution code.
Between $N=12$ and $N=24$, the exterior $L^2$ norm falls from $1.1\times10^{-4}$ to $1.0\times10^{-5}$ for the Hamiltonian constraint and from $3.4\times10^{-5}$ to $2.5\times10^{-6}$ for the momentum constraint.
Since all three grids sample the same spectral solution, this decrease is consistent with truncation error from the evolution grid dominating the measured initial residuals.

\section{Details of the discretization}\label{app:discrete}
\subsection{Compactification and grid}
We set $\Omega_0=0.42$ on the plateau ending at $r_0\approx0.64$, which corresponds to an areal radius of $20M_0$ on the reference slice.
The blend to the exterior profile ends at $r_\Omega=r_0+0.25(1-r_0)$, with $z=(r-r_0)/(r_\Omega-r_0)$ in the weight $w(z)$.
For the binary, the Cartesian core covers $[-0.2,0.2]^3$, and six cubed-sphere patches cover each of eleven radial layers between $r=0.18$ and $r=1$.
The two outermost layers are subdivided radially, so that the radial spacing next to $\scri$ is $0.06/(4N)$.
The binary runs use seven-point (sixth-order) angular stencils in the shells; the single black hole runs use five-point (fourth-order) stencils.
The Cartesian core and innermost shell layer overlap by $N/4$ evolved cells.
Adaptive refinement tracks the punctures~\cite{Bruegmann:2006ulg,Clough:2015sqa,Rashti:2023wfe} with up to three levels above the base Cartesian mesh.
We refine a Cartesian block if $\chi_C=\Omega_0^2\cbar/k^2$ falls below $0.2$ on the block or if the block lies within the refinement sphere of a tracked puncture.
The sphere extends $N/6$ finest-level cells beyond the horizon radius.
A block may coarsen once it is outside this region and $\chi_C>0.25$.
The single black hole tests of Sec.~\ref{sec:single-hole} use the same construction with a box of half-width $0.2$, a static refined cube of half-width $0.05$ at the center, and shells that start at $r=0.18$.

\subsection{Boundary equations}\label{sec:appendix_scri_penalty}
For the geometric variables listed in Sec.~\ref{sec:scri-closure}, the discrete surface evolution is
\begin{equation}
 \left.\partial_t U\right|_{\scri}
 =R_U-\partial_r S_U+\frac{\sigma_{\rm p}}{\Delta r}(4S_U-8\mathcal C_U),
 \qquad \sigma_{\rm p}=0.5,
\end{equation}
where $\Delta r$ is the radial spacing next to $\scri$.
We extrapolate $\Upsilon^i-\tilde\Gamma^i$ to the surface from five interior radial gridpoints.

\subsection{Coupling across the overlap}
With $d=P_cq_c-P_sq_s$ the difference of the two solutions on common sample points, we add
\begin{equation}\begin{aligned}
 \dot q_c\big|_{\rm agr}&=-\kappa_{\rm agr} H_c^{-1}P_c^T Wd,\\
 \dot q_s\big|_{\rm agr}&=+\kappa_{\rm agr} H_s^{-1}P_s^T Wd,
\end{aligned}\label{eq:binary-agreement}\end{equation}
where $P_c$ and $P_s$ are the sampling operators, $H_c$ and $H_s$ are positive coordinate-volume weights, $W$ contains nonnegative sampling weights, and $\kappa_{\rm agr}=1$.
The quadratic energy $E=\tfrac12(q_c^TH_cq_c+q_s^TH_sq_s)$ then obeys $\dot E=-\kappa_{\rm agr}\,d^TWd\le0$ for the penalty alone.

\subsection{Dissipation and time stepping}
We add Kreiss--Oliger dissipation of eighth order~\cite{Gustafsson2013,Babiuc:2007vr} with $\epsilon=0.1$,
\begin{equation}\begin{gathered}
 Q_{\rm KO}u=-\frac{\epsilon N}{2^8}V^{-1}B_4^TWB_4u,\\
 B_4=(1,-4,6,-4,1),
\end{gathered}\end{equation}
where $V$ contains coordinate-volume weights and $W$ contains positive line weights and a radial taper.
Within a patch $Q_{\rm KO}$ has the form of dissipation operators compatible with summation by parts~\cite{Mattsson2004,Diener:2005tn} and is negative semidefinite in the $V$-weighted norm.
The taper is
\begin{equation}\begin{aligned}
 \vartheta(r)&=\max(0,1-r^2/0.64)^6,\\
 \vartheta_{\rm ang}(r)&=\max\left[\vartheta(r),\,f_0\,S\!\left(\frac{r-r_1}{r_2-r_1}\right)S\!\left(\frac{r_4-r}{r_4-r_3}\right)\right],
\end{aligned}\label{eq:angular-floor}\end{equation}
where $S(x)=x^3(10-15x+6x^2)$ for $0\le x\le1$ and takes its endpoint values outside that interval.
We use $\vartheta$ on Cartesian blocks and radial shell lines to confine dissipation to the strong-field region.
On angular shell lines, $\vartheta_{\rm ang}$ extends the dissipation farther into the exterior, with $f_0=0.65$, $(r_1,r_2)=(0.55,0.65)$, and $(r_3,r_4)=(0.91,0.96)$.
In the shells the dissipation acts on the deviation of each field from the stationary reference, so that the reference itself is not dissipated, and it is tapered to zero before the rows next to $\scri$.
For grid spacing $\Delta x$, the dissipation scales as $N(\Delta x)^8=\mathcal O((\Delta x)^7)$ (since $N\propto(\Delta x)^{-1}$) on smooth fields and converges away under refinement.
The multirate scheme assigns a block on time-step level $\ell$ a step $2^{-\ell}$ times the base step.
We apply a floor of $10^{-10}$ to the evolved $\cbar$, active only at the punctures.

\subsection{Reference residuals}
For each field $q$, we difference the residual $q-q_*$ and add the analytic derivatives of the stationary reference $q_*$.
For the conformal factor the residual is divided by a positive fixed weight $w_\chi(r)$,
\begin{align}
 w_\chi &= a^2+w\!\left(\frac{r-a}{b-a}\right)(r^2-a^2),
 \nonumber\\
 a &= 0.30,\qquad b=0.55,\qquad
 v=\frac{\cbar-\cbar_*}{w_\chi},
 \nonumber\\
 \cbar_i &= \cbar_{*,i}+w_{\chi,i}v+w_\chi v_i,
 \nonumber\\
 \cbar_{ij} &= \cbar_{*,ij}+w_{\chi,ij}v+w_{\chi,i}v_j
 \nonumber\\
 &\quad +w_{\chi,j}v_i+w_\chi v_{ij},
 \label{eq:regular-chi-weight}
\end{align}
where $w$ is the blending weight of Sec.~\ref{sec:formulation}, so that $w_\chi=a^2$ for $r\le a$ and $w_\chi=r^2$ for $r\ge b$.
The residual is thus regular at the origin, while the outer representation is the one adapted to $\scri$.

\subsection{Algebraic projection}
After each Runge--Kutta stage of the binary evolution, we enforce the unit-determinant and trace-free conditions in the volume and on $\scri$ by applying the projections
\begin{equation}
 \begin{aligned}
  \tg_{ij} &\to (\det\tg)^{-1/3}\,\tg_{ij},\\
  \Abar_{ij} &\to \Abar_{ij}
    -\tfrac13\tg_{ij}\,\tg^{kl}\Abar_{kl}.
 \end{aligned}
\end{equation}

\subsection{Lapse Hessian in the gauge blend}
In the region where the inner and outer gauges are blended, the radial second derivative of the lapse residual is replaced by
\begin{equation}
 D_{rr}^{\rm comp}=(1-W_{rr})D_{rr}+W_{rr} D_rD_r,
\end{equation}
to suppress high-frequency radial oscillations where the radial Kreiss--Oliger dissipation has tapered to zero, with a $C^2$ window $W_{rr}$ that equals one for $0.780\le r\le0.861$ and vanishes for $r\le0.712$ and $r\ge0.888$; angular and mixed derivatives are unchanged.

\subsection{Constraints}
The constraints of Sec.~\ref{sec:diagnostics} are evaluated as
\begin{align}
 \mathcal H&=\Omega^2(\bar R-\Abar ^2)+\tfrac23K^2\nonumber\\ &\quad+4\Omega\bar\Delta\Omega-6G,\\
 \mathcal M_i&=\Omega \tg ^{jk}\left(\widetilde D_j\Abar _{ki}-\tfrac32\Abar _{ki}\partial_j\log\cbar\right)
\nonumber\\ &\quad-\tfrac23\partial_iK-2\tg ^{jk}\Abar _{ki}\Omega_j.
\end{align}
\bibliography{references}

@article{frauendiener_numerical_2002,
	title = {Numerical evolution of axisymmetric, isolated systems in general relativity},
	volume = {66},
	url = {https://link.aps.org/doi/10.1103/PhysRevD.66.124004},
	doi = {10.1103/PhysRevD.66.124004},
	number = {12},
	journal = {Physical Review D},
	publisher = {American Physical Society},
	author = {Frauendiener, Jörg and Hein, Matthias},
	month = dec,
	year = {2002},
	pages = {124004},
}

@article{frauendiener_numerical_1998,
	title = {Numerical treatment of the hyperboloidal initial value problem for the vacuum {Einstein} equations. {II}. {The} evolution equations},
	volume = {58},
	url = {https://link.aps.org/doi/10.1103/PhysRevD.58.064003},
	doi = {10.1103/PhysRevD.58.064003},
	number = {6},
	journal = {Physical Review D},
	publisher = {American Physical Society},
	author = {Frauendiener, Jörg},
	month = aug,
	year = {1998},
	pages = {064003},
}

@article{frauendiener_fully_2025,
	title = {Fully {Nonlinear} {Gravitational} {Wave} {Simulations} from {Past} to {Future} {Null} {Infinity}},
	volume = {134},
	url = {https://link.aps.org/doi/10.1103/PhysRevLett.134.161401},
	doi = {10.1103/PhysRevLett.134.161401},
	number = {16},
	journal = {Physical Review Letters},
	publisher = {American Physical Society},
	author = {Frauendiener, Jörg and Stevens, Chris and Thwala, Sebenele},
	month = apr,
	year = {2025},
	pages = {161401},
}

@article{gasperin_weak_2019,
	title = {The weak null condition in free-evolution schemes for numerical relativity: dual foliation {GHG} with constraint damping},
	volume = {36},
	issn = {0264-9381},
	shorttitle = {The weak null condition in free-evolution schemes for numerical relativity},
	url = {https://doi.org/10.1088/1361-6382/ab3f0b},
	doi = {10.1088/1361-6382/ab3f0b},
	number = {19},
	journal = {Classical and Quantum Gravity},
	publisher = {IOP Publishing},
	author = {Gasperín, Edgar and Hilditch, David},
	month = sep,
	year = {2019},
	pages = {195016},
}

@article{duarte_peeling_2022,
	title = {Peeling in generalized harmonic gauge},
	volume = {39},
	issn = {0264-9381},
	url = {https://doi.org/10.1088/1361-6382/ac89c5},
	doi = {10.1088/1361-6382/ac89c5},
	number = {21},
	journal = {Classical and Quantum Gravity},
	publisher = {IOP Publishing},
	author = {Duarte, Miguel and Feng, Justin and Gasperín, Edgar and Hilditch, David},
	month = oct,
	year = {2022},
	pages = {215003},
}

@misc{duarte_regularizing_2022,
	title = {Regularizing {Dual}-{Frame} {Generalized} {Harmonic} {Gauge} at {Null} {Infinity}},
	url = {http://arxiv.org/abs/2206.13661},
	doi = {10.48550/arXiv.2206.13661},
	publisher = {arXiv},
	author = {Duarte, Miguel and Gasperín, Edgar and Feng, Justin C. and Hilditch, David},
	month = jun,
	year = {2022},
	note = {arXiv:2206.13661 [gr-qc]},
}

@misc{peterson_strong_2025,
	title = {Strong hyperboloidal compactification for the spherical {DF}-{GHG} formulation of {GR}},
	url = {http://arxiv.org/abs/2506.03078},
	doi = {10.48550/arXiv.2506.03078},
	publisher = {arXiv},
	author = {Peterson, Christian and Hilditch, David},
	month = jun,
	year = {2025},
	note = {arXiv:2506.03078 [gr-qc]},
}

@misc{zenginoglu_hyperboloidal_2026,
	title = {Hyperboloidal {Evolution} of the {Einstein} {Equations} at {Null} {Infinity} for {Gravitational}-{Wave} {Extraction} and {Matching}},
	url = {http://arxiv.org/abs/2611.41779},
	doi = {10.48550/arXiv.2611.41779},
	publisher = {arXiv},
	author = {Zenginoğlu, Anıl and Nützi, Andrea and Bernuzzi, Sebastiano},
	month = nov,
	year = {2026},
	note = {arXiv:2611.41779 [gr-qc]},
}

@phdthesis{Nutzi:2023uly,
    author = {N{\"u}tzi, Andrea},
    title = "{Maurer-Cartan perturbation theory and scattering amplitudes in general relativity}",
    doi = "10.3929/ethz-b-000625781",
    school = "Zurich, ETH",
    year = "2023"
}

@misc{Nutzi:2025kqc,
    author = {N{\"u}tzi, Andrea},
    title = "{Perturbations of Minkowski spacetime with regular conformal compactification}",
    eprint = "2510.01964",
    archivePrefix = "arXiv",
    primaryClass = "gr-qc",
    month = "10",
    year = "2025"
}

@article{Daszuta2021,
  author = {Daszuta, Boris and Zappa, Francesco and Cook, William and Radice, David and Bernuzzi, Sebastiano and Morozova, Viktoriya},
  title = {{GR-Athena++}: Puncture Evolutions on Vertex-centered Oct-tree Adaptive Mesh Refinement},
  journal = {Astrophys. J. Suppl.}, volume = {257}, number = {2}, pages = {25}, year = {2021},
  doi = {10.3847/1538-4365/ac157b},
  eprint = {2101.08289},
  archivePrefix = {arXiv},
  primaryClass = {gr-qc}
}

@article{friedrich_existence_1986,
	title = {On the existence of $n$-geodesically complete or future complete solutions of {Einstein}'s field equations with smooth asymptotic structure},
	volume = {107},
	issn = {1432-0916},
	url = {https://doi.org/10.1007/BF01205488},
	doi = {10.1007/BF01205488},
	number = {4},
	journal = {Communications in Mathematical Physics},
	author = {Friedrich, Helmut},
	month = dec,
	year = {1986},
	pages = {587--609},
}

@article{Penrose1963,
 author={Penrose, Roger}, title={Asymptotic Properties of Fields and Space-Times},
 journal={Phys. Rev. Lett.}, volume={10}, pages={66--68}, year={1963}, doi={10.1103/PhysRevLett.10.66}}

@article{Zenginoglu2008,
 author={Zengino{\u g}lu, An{\i}l}, title={Hyperboloidal foliations and scri-fixing},
 journal={Class. Quantum Grav.}, volume={25}, pages={145002}, year={2008},
 doi={10.1088/0264-9381/25/14/145002}, eprint={0712.4333}, archivePrefix={arXiv}}

@article{MoncriefRinne2009,
 author={Moncrief, Vincent and Rinne, Oliver}, title={Regularity of the {Einstein} Equations at Future Null Infinity},
 journal={Class. Quantum Grav.}, volume={26}, pages={125010}, year={2009},
 doi={10.1088/0264-9381/26/12/125010}, eprint={0811.4109}, archivePrefix={arXiv}}

@article{Rinne2010,
 author={Rinne, Oliver}, title={An axisymmetric evolution code for the {Einstein} equations on hyperboloidal slices},
 journal={Class. Quantum Grav.}, volume={27}, pages={035014}, year={2010},
 doi={10.1088/0264-9381/27/3/035014}, eprint={0910.0139}, archivePrefix={arXiv}}

@article{Reisswig2009,
 author={Reisswig, C. and Bishop, N. T. and Pollney, D. and Szil{\'a}gyi, B.},
 title={Unambiguous determination of gravitational waveforms from binary black hole mergers},
 journal={Phys. Rev. Lett.}, volume={103}, pages={221101}, year={2009},
 doi={10.1103/PhysRevLett.103.221101}, eprint={0907.2637}, archivePrefix={arXiv}}

@article{Hilditch2013,
 author={Hilditch, David and Bernuzzi, Sebastiano and Thierfelder, Marcus and Cao, Zhoujian and Tichy, Wolfgang and Br{\"u}gmann, Bernd},
 title={Compact binary evolutions with the {Z4c} formulation},
 journal={Phys. Rev. D}, volume={88}, pages={084057}, year={2013},
 doi={10.1103/PhysRevD.88.084057}, eprint={1212.2901}, archivePrefix={arXiv}}

@article{Zhu2025,
 author={Zhu, Hengrui and Fields, Jacob and Zappa, Francesco and Radice, David and Stone, James M. and Rashti, Alireza and Cook, William and Bernuzzi, Sebastiano and Daszuta, Boris},
 title={Performance-Portable Numerical Relativity with {AthenaK}},
 journal={Astrophys. J. Suppl. Ser.}, volume={278}, pages={50}, year={2025}, doi={10.3847/1538-4365/adcf96}, eprint={2409.10383}, archivePrefix={arXiv}, primaryClass={gr-qc}}

@article{Gundlach1998,
 author={Gundlach, Carsten}, title={Pseudo-spectral apparent horizon finders: an efficient new algorithm},
 journal={Phys. Rev. D}, volume={57}, pages={863--875}, year={1998},
 doi={10.1103/PhysRevD.57.863}, eprint={gr-qc/9707050}, archivePrefix={arXiv}}

@misc{ZhuTruongInPrep,
  author = {Zhu, Hengrui and Truong, Chau},
  title = {Telegrapher gauge for puncture evolutions of ultra-relativistic black holes},
  note = {in preparation},
  year = {2026}
}

@misc{Zhu:2026mhn,
    author = "Zhu, Hengrui and Pretorius, Frans and Stone, James M.",
    title = "{Trapping, Irregular Waveforms, and Efficient Radiation in Ultra-relativistic Black Hole Encounters}",
    eprint = "2604.26253",
    archivePrefix = "arXiv",
    primaryClass = "gr-qc",
    month = "4",
    year = "2026"
}

@article{Barkett2020,
 author={Barkett, Kevin and Moxon, Jordan and Scheel, Mark A. and Szil{\'a}gyi, B{\'e}la},
 title={Spectral Cauchy-characteristic extraction of the gravitational wave news function},
 journal={Phys. Rev. D}, volume={102}, pages={024004}, year={2020},
 doi={10.1103/PhysRevD.102.024004}, eprint={1910.09677}, archivePrefix={arXiv}, primaryClass={gr-qc}}

@article{Moxon2021,
 author={Moxon, Jordan and Scheel, Mark A. and Teukolsky, Saul A. and Deppe, Nils and Fischer, Nils and H{\'e}bert, Francois and Kidder, Lawrence E. and Throwe, William},
 title={{SpECTRE} Cauchy-characteristic evolution system for rapid, precise waveform extraction},
 journal={Phys. Rev. D}, volume={107}, number={6}, pages={064013}, year={2023},
 doi={10.1103/PhysRevD.107.064013}, eprint={2110.08635}, archivePrefix={arXiv}, primaryClass={gr-qc}}

@misc{Vano-Vinuales:2026izp,
 author={Va{\~n}{\'o}-Vi{\~n}uales, Alex},
 title={Free hyperboloidal evolution in {3D}: gauge waves and constraint-violating gravitational waves},
 year={2026}, eprint={2611.31379}, archivePrefix={arXiv}, primaryClass={gr-qc}}

@article{Mitman:2021xkq,
    author = "Mitman, Keefe and others",
    title = "{Fixing the BMS frame of numerical relativity waveforms}",
    eprint = "2105.02300",
    archivePrefix = "arXiv",
    primaryClass = "gr-qc",
    doi = "10.1103/PhysRevD.104.024051",
    journal = "Phys. Rev. D",
    volume = "104",
    number = "2",
    pages = "024051",
    year = "2021"
}

@article{Mitman:2022kwt,
    author = "Mitman, Keefe and others",
    title = "{Fixing the BMS frame of numerical relativity waveforms with BMS charges}",
    eprint = "2208.04356",
    archivePrefix = "arXiv",
    primaryClass = "gr-qc",
    doi = "10.1103/PhysRevD.106.084029",
    journal = "Phys. Rev. D",
    volume = "106",
    number = "8",
    pages = "084029",
    year = "2022"
}

@article{MaganaZertuche:2021syq,
    author = "Maga{\~n}a Zertuche, Lorena and others",
    title = "{High precision ringdown modeling: Multimode fits and BMS frames}",
    eprint = "2110.15922",
    archivePrefix = "arXiv",
    primaryClass = "gr-qc",
    doi = "10.1103/PhysRevD.105.104015",
    journal = "Phys. Rev. D",
    volume = "105",
    number = "10",
    pages = "104015",
    year = "2022"
}

@article{Mitman:2024uss,
    author = "Mitman, Keefe and others",
    title = "{A review of gravitational memory and BMS frame fixing in numerical relativity}",
    eprint = "2405.08868",
    archivePrefix = "arXiv",
    primaryClass = "gr-qc",
    doi = "10.1088/1361-6382/ad83c2",
    journal = "Class. Quant. Grav.",
    volume = "41",
    number = "22",
    pages = "223001",
    year = "2024"
}

@article{Mitman:2020bjf,
    author = "Mitman, Keefe and others",
    title = "{Adding gravitational memory to waveform catalogs using BMS balance laws}",
    eprint = "2011.01309",
    archivePrefix = "arXiv",
    primaryClass = "gr-qc",
    doi = "10.1103/PhysRevD.103.024031",
    journal = "Phys. Rev. D",
    volume = "103",
    number = "2",
    pages = "024031",
    year = "2021"
}

@article{Boyle:2015nqa,
    author = "Boyle, Michael",
    title = "{Transformations of asymptotic gravitational-wave data}",
    eprint = "1509.00862",
    archivePrefix = "arXiv",
    primaryClass = "gr-qc",
    doi = "10.1103/PhysRevD.93.084031",
    journal = "Phys. Rev. D",
    volume = "93",
    number = "8",
    pages = "084031",
    year = "2016"
}

@article{Moreschi:1988pc,
    author = "Moreschi, O. M.",
    title = "{Supercenter of Mass System at Future Null Infinity}",
    doi = "10.1088/0264-9381/5/3/004",
    journal = "Class. Quant. Grav.",
    volume = "5",
    pages = "423--435",
    year = "1988"
}

@article{Moreschi:1998mw,
    author = "Moreschi, Osvaldo M. and Dain, Sergio",
    title = "{Rest frame system for asymptotically flat space-times}",
    eprint = "gr-qc/0203075",
    archivePrefix = "arXiv",
    doi = "10.1063/1.532646",
    journal = "J. Math. Phys.",
    volume = "39",
    pages = "6631--6650",
    year = "1998"
}

@article{Dain:2000lij,
    author = "Dain, Sergio and Moreschi, Osvaldo M.",
    title = "{General existence proof for rest frame systems in asymptotically flat space-time}",
    eprint = "gr-qc/0203048",
    archivePrefix = "arXiv",
    doi = "10.1088/0264-9381/17/18/305",
    journal = "Class. Quant. Grav.",
    volume = "17",
    pages = "3663--3672",
    year = "2000"
}

@article{Flanagan:2015pxa,
    author = "Flanagan, {\'E}anna {\'E}. and Nichols, David A.",
    title = "{Conserved charges of the extended Bondi-Metzner-Sachs algebra}",
    eprint = "1510.03386",
    archivePrefix = "arXiv",
    primaryClass = "hep-th",
    doi = "10.1103/PhysRevD.95.044002",
    journal = "Phys. Rev. D",
    volume = "95",
    number = "4",
    pages = "044002",
    year = "2017",
    note = "[Erratum: Phys.Rev.D 108, 069902 (2023)]"
}

@article{Dray:1984rfa,
    author = "Dray, T. and Streubel, M.",
    title = "{Angular momentum at null infinity}",
    doi = "10.1088/0264-9381/1/1/005",
    journal = "Class. Quant. Grav.",
    volume = "1",
    number = "1",
    pages = "15--26",
    year = "1984"
}

@article{Bondi:1962px,
    author = "Bondi, H. and van der Burg, M. G. J. and Metzner, A. W. K.",
    title = "{Gravitational waves in general relativity. 7. Waves from axisymmetric isolated systems}",
    doi = "10.1098/rspa.1962.0161",
    journal = "Proc. Roy. Soc. Lond. A",
    volume = "269",
    pages = "21--52",
    year = "1962"
}

@article{Sachs:1962wk,
    author = "Sachs, R. K.",
    title = "{Gravitational waves in general relativity. 8. Waves in asymptotically flat space-times}",
    doi = "10.1098/rspa.1962.0206",
    journal = "Proc. Roy. Soc. Lond. A",
    volume = "270",
    pages = "103--126",
    year = "1962"
}

@article{Sachs:1962zza,
    author = "Sachs, R.",
    title = "{Asymptotic symmetries in gravitational theory}",
    doi = "10.1103/PhysRev.128.2851",
    journal = "Phys. Rev.",
    volume = "128",
    pages = "2851--2864",
    year = "1962"
}

@article{Moxon:2020gha,
    author = "Moxon, Jordan and Scheel, Mark A. and Teukolsky, Saul A.",
    title = "{Improved Cauchy-characteristic evolution system for high-precision numerical relativity waveforms}",
    eprint = "2007.01339",
    archivePrefix = "arXiv",
    primaryClass = "gr-qc",
    doi = "10.1103/PhysRevD.102.044052",
    journal = "Phys. Rev. D",
    volume = "102",
    number = "4",
    pages = "044052",
    year = "2020"
}

@article{Bishop:1996gt,
    author = "Bishop, Nigel T. and Gomez, Roberto and Lehner, Luis and Winicour, Jeffrey",
    title = "{Cauchy-characteristic extraction in numerical relativity}",
    eprint = "gr-qc/9705033",
    archivePrefix = "arXiv",
    reportNumber = "PRINT-96-225 (SOUTH-AFRICA)",
    doi = "10.1103/PhysRevD.54.6153",
    journal = "Phys. Rev. D",
    volume = "54",
    pages = "6153--6165",
    year = "1996"
}

@article{Boyle:2009vi,
    author = "Boyle, Michael and Mroue, Abdul H.",
    title = "{Extrapolating gravitational-wave data from numerical simulations}",
    eprint = "0905.3177",
    archivePrefix = "arXiv",
    primaryClass = "gr-qc",
    doi = "10.1103/PhysRevD.80.124045",
    journal = "Phys. Rev. D",
    volume = "80",
    pages = "124045",
    year = "2009"
}

@article{Diener:2005tn,
    author = "Diener, Peter and Dorband, Ernst Nils and Schnetter, Erik and Tiglio, Manuel",
    title = "{New, efficient, and accurate high order derivative and dissipation operators satisfying summation by parts, and applications in three-dimensional multi-block evolutions}",
    eprint = "gr-qc/0512001",
    archivePrefix = "arXiv",
    reportNumber = "LSU-REL-113005, AEI-2005-175",
    doi = "10.1007/s10915-006-9123-7",
    journal = "J. Sci. Comput.",
    volume = "32",
    pages = "109--145",
    year = "2007"
}

@article{Babiuc:2007vr,
    author = "Babiuc, M. C. and others",
    title = "{Implementation of standard testbeds for numerical relativity}",
    eprint = "0709.3559",
    archivePrefix = "arXiv",
    primaryClass = "gr-qc",
    doi = "10.1088/0264-9381/25/12/125012",
    journal = "Class. Quant. Grav.",
    volume = "25",
    pages = "125012",
    year = "2008"
}

@article{Bernuzzi:2009ex,
    author = "Bernuzzi, Sebastiano and Hilditch, David",
    title = "{Constraint violation in free evolution schemes: Comparing BSSNOK with a conformal decomposition of Z4}",
    eprint = "0912.2920",
    archivePrefix = "arXiv",
    primaryClass = "gr-qc",
    doi = "10.1103/PhysRevD.81.084003",
    journal = "Phys. Rev. D",
    volume = "81",
    pages = "084003",
    year = "2010"
}

@article{Weyhausen:2011cg,
    author = "Weyhausen, Andreas and Bernuzzi, Sebastiano and Hilditch, David",
    title = "{Constraint damping for the Z4c formulation of general relativity}",
    eprint = "1107.5539",
    archivePrefix = "arXiv",
    primaryClass = "gr-qc",
    doi = "10.1103/PhysRevD.85.024038",
    journal = "Phys. Rev. D",
    volume = "85",
    pages = "024038",
    year = "2012"
}

@article{Gundlach:2005eh,
    author = "Gundlach, Carsten and Martin-Garcia, Jose M. and Calabrese, Gioel and Hinder, Ian",
    title = "{Constraint damping in the Z4 formulation and harmonic gauge}",
    eprint = "gr-qc/0504114",
    archivePrefix = "arXiv",
    doi = "10.1088/0264-9381/22/17/025",
    journal = "Class. Quant. Grav.",
    volume = "22",
    pages = "3767--3774",
    year = "2005"
}

@article{Campanelli:2005dd,
    author = "Campanelli, Manuela and Lousto, C. O. and Marronetti, P. and Zlochower, Y.",
    title = "{Accurate evolutions of orbiting black-hole binaries without excision}",
    eprint = "gr-qc/0511048",
    archivePrefix = "arXiv",
    doi = "10.1103/PhysRevLett.96.111101",
    journal = "Phys. Rev. Lett.",
    volume = "96",
    pages = "111101",
    year = "2006"
}

@article{Baker:2005vv,
    author = "Baker, John G. and Centrella, Joan and Choi, Dae-Il and Koppitz, Michael and van Meter, James",
    title = "{Gravitational wave extraction from an inspiraling configuration of merging black holes}",
    eprint = "gr-qc/0511103",
    archivePrefix = "arXiv",
    doi = "10.1103/PhysRevLett.96.111102",
    journal = "Phys. Rev. Lett.",
    volume = "96",
    pages = "111102",
    year = "2006"
}

@article{Alcubierre:2002kk,
    author = "Alcubierre, Miguel and Bruegmann, Bernd and Diener, Peter and Koppitz, Michael and Pollney, Denis and Seidel, Edward and Takahashi, Ryoji",
    title = "{Gauge conditions for long term numerical black hole evolutions without excision}",
    eprint = "gr-qc/0206072",
    archivePrefix = "arXiv",
    reportNumber = "AEI-2002-037",
    doi = "10.1103/PhysRevD.67.084023",
    journal = "Phys. Rev. D",
    volume = "67",
    pages = "084023",
    year = "2003"
}

@article{Zenginoglu:2008pw,
    author = "Zenginoglu, Anil",
    title = "{Hyperboloidal evolution with the Einstein equations}",
    eprint = "0808.0810",
    archivePrefix = "arXiv",
    primaryClass = "gr-qc",
    reportNumber = "AEI-2008-050",
    doi = "10.1088/0264-9381/25/19/195025",
    journal = "Class. Quant. Grav.",
    volume = "25",
    pages = "195025",
    year = "2008"
}

@article{Zenginoglu:2010cq,
    author = "Zenginoglu, Anil",
    title = "{Hyperboloidal layers for hyperbolic equations on unbounded domains}",
    eprint = "1008.3809",
    archivePrefix = "arXiv",
    primaryClass = "math.NA",
    doi = "10.1016/j.jcp.2010.12.016",
    journal = "J. Comput. Phys.",
    volume = "230",
    pages = "2286--2302",
    year = "2011"
}

@article{Frauendiener:2000mk,
    author = "Frauendiener, Jorg",
    title = "{Conformal infinity}",
    doi = "10.12942/lrr-2000-4",
    journal = "Living Rev. Rel.",
    volume = "3",
    pages = "4",
    year = "2000"
}

@article{Hubner:2000pb,
    author = "Hubner, Peter",
    title = "{From now to timelike infinity on a finite grid}",
    eprint = "gr-qc/0010069",
    archivePrefix = "arXiv",
    reportNumber = "AEI-2000-069",
    doi = "10.1088/0264-9381/18/10/305",
    journal = "Class. Quant. Grav.",
    volume = "18",
    pages = "1871--1884",
    year = "2001"
}

@article{Bardeen:2011ip,
    author = "Bardeen, James M. and Sarbach, Olivier and Buchman, Luisa T.",
    title = "{Tetrad formalism for numerical relativity on conformally compactified constant mean curvature hypersurfaces}",
    eprint = "1101.5479",
    archivePrefix = "arXiv",
    primaryClass = "gr-qc",
    doi = "10.1103/PhysRevD.83.104045",
    journal = "Phys. Rev. D",
    volume = "83",
    pages = "104045",
    year = "2011"
}

@article{Rinne:2013qc,
    author = "Rinne, Oliver and Moncrief, Vincent",
    title = "{Hyperboloidal Einstein-matter evolution and tails for scalar and Yang-Mills fields}",
    eprint = "1301.6174",
    archivePrefix = "arXiv",
    primaryClass = "gr-qc",
    reportNumber = "AEI-2013-043",
    doi = "10.1088/0264-9381/30/9/095009",
    journal = "Class. Quant. Grav.",
    volume = "30",
    number = "9",
    pages = "095009",
    year = "2013"
}

@article{Vano-Vinuales:2014ada,
    author = "Va{\~n}{\'o}-Vi{\~n}uales, Alex and Husa, Sascha",
    title = "{Unconstrained hyperboloidal evolution of black holes in spherical symmetry with GBSSN and Z4c}",
    eprint = "1412.4801",
    archivePrefix = "arXiv",
    primaryClass = "gr-qc",
    doi = "10.1088/1742-6596/600/1/012061",
    journal = "J. Phys. Conf. Ser.",
    volume = "600",
    number = "1",
    pages = "012061",
    year = "2015"
}

@phdthesis{Vano-Vinuales:2015lhj,
    author = "Va{\~n}{\'o}-Vi{\~n}uales, Alex",
    title = "{Free evolution of the hyperboloidal initial value problem in spherical symmetry}",
    eprint = "1512.00776",
    archivePrefix = "arXiv",
    primaryClass = "gr-qc",
    school = "U. Iles Balears, Palma",
    year = "2015"
}

@article{Vano-Vinuales:2023yzs,
    author = "Va{\~n}{\'o}-Vi{\~n}uales, Alex",
    title = "{Spherically symmetric black hole spacetimes on hyperboloidal slices}",
    eprint = "2304.05384",
    archivePrefix = "arXiv",
    primaryClass = "gr-qc",
    doi = "10.3389/fams.2023.1206017",
    journal = "Front. Appl. Math. Stat.",
    volume = "9",
    pages = "1206017",
    year = "2023"
}

@article{Vano-Vinuales:2024tat,
    author = "Va{\~n}{\'o}-Vi{\~n}uales, Alex and Valente, Tiago",
    title = "{Height-function-based 4D reference metrics for hyperboloidal evolution}",
    eprint = "2408.08952",
    archivePrefix = "arXiv",
    primaryClass = "gr-qc",
    doi = "10.1007/s10714-024-03323-8",
    journal = "Gen. Rel. Grav.",
    volume = "56",
    number = "11",
    pages = "135",
    year = "2024"
}

@article{Hilditch:2016xzh,
    author = {Hilditch, David and Harms, Enno and Bugner, Marcus and R{\"u}ter, Hannes and Br{\"u}gmann, Bernd},
    title = "{The evolution of hyperboloidal data with the dual foliation formalism: mathematical analysis and wave equation tests}",
    eprint = "1609.08949",
    archivePrefix = "arXiv",
    primaryClass = "gr-qc",
    doi = "10.1088/1361-6382/aaa4ac",
    journal = "Class. Quant. Grav.",
    volume = "35",
    number = "5",
    pages = "055003",
    year = "2018"
}

@article{Peterson:2024bxk,
    author = "Peterson, Christian and Gautam, Shalabh and Va{\~n}{\'o}-Vi{\~n}uales, Alex and Hilditch, David",
    title = "{Spherical evolution of the generalized harmonic gauge formulation of general relativity on compactified hyperboloidal slices}",
    eprint = "2409.02994",
    archivePrefix = "arXiv",
    primaryClass = "gr-qc",
    doi = "10.1103/PhysRevD.110.124033",
    journal = "Phys. Rev. D",
    volume = "110",
    number = "12",
    pages = "124033",
    year = "2024"
}

@article{Morales:2016rgt,
    author = "Morales, Manuel D. and Sarbach, Olivier",
    title = "{Evolution of scalar fields surrounding black holes on compactified constant mean curvature hypersurfaces}",
    eprint = "1609.05756",
    archivePrefix = "arXiv",
    primaryClass = "gr-qc",
    doi = "10.1103/PhysRevD.95.044001",
    journal = "Phys. Rev. D",
    volume = "95",
    number = "4",
    pages = "044001",
    year = "2017"
}

@article{PanossoMacedo:2024nkw,
    author = "Panosso Macedo, Rodrigo and Zenginoglu, Anil",
    title = "{Hyperboloidal approach to quasinormal modes}",
    eprint = "2409.11478",
    archivePrefix = "arXiv",
    primaryClass = "gr-qc",
    doi = "10.3389/fphy.2024.1497601",
    journal = "Front. in Phys.",
    volume = "12",
    pages = "1497601",
    year = "2024"
}

@article{Vano-Vinuales:2014koa,
    author = "Va{\~n}{\'o}-Vi{\~n}uales, Alex and Husa, Sascha and Hilditch, David",
    title = "{Spherical symmetry as a test case for unconstrained hyperboloidal evolution}",
    eprint = "1412.3827",
    archivePrefix = "arXiv",
    primaryClass = "gr-qc",
    doi = "10.1088/0264-9381/32/17/175010",
    journal = "Class. Quant. Grav.",
    volume = "32",
    number = "17",
    pages = "175010",
    year = "2015"
}

@article{Vano-Vinuales:2017qij,
    author = "Va{\~n}{\'o}-Vi{\~n}uales, Alex and Husa, Sascha",
    title = "{Spherical symmetry as a test case for unconstrained hyperboloidal evolution II: gauge conditions}",
    eprint = "1705.06298",
    archivePrefix = "arXiv",
    primaryClass = "gr-qc",
    doi = "10.1088/1361-6382/aaa4e2",
    journal = "Class. Quant. Grav.",
    volume = "35",
    number = "4",
    pages = "045014",
    year = "2018"
}

@article{Alvares:2025jjm,
    author = "{\'A}lvares, Jo{\~a}o D. and Va{\~n}{\'o}-Vi{\~n}uales, Alex",
    title = "{Free hyperboloidal evolution of the Einstein{\textendash}Maxwell{\textendash}Klein{\textendash}Gordon system}",
    eprint = "2505.17176",
    archivePrefix = "arXiv",
    primaryClass = "gr-qc",
    doi = "10.1088/1361-6382/adf0b9",
    journal = "Class. Quant. Grav.",
    volume = "42",
    number = "15",
    pages = "155018",
    year = "2025"
}

@phdthesis{Zenginoglu:2007it,
    author = "Zenginoglu, Anil",
    title = "{A conformal approach to numerical calculations of asymptotically flat spacetimes}",
    eprint = "0711.0873",
    archivePrefix = "arXiv",
    primaryClass = "gr-qc",
    reportNumber = "AEI-2007-154",
    school = "Potsdam U., Inst. of Math.",
    year = "2007"
}

@article{Hannam:2006vv,
    author = "Hannam, Mark and Husa, Sascha and Pollney, Denis and Bruegmann, Bernd and O'Murchadha, Niall",
    title = "{Geometry and regularity of moving punctures}",
    eprint = "gr-qc/0606099",
    archivePrefix = "arXiv",
    doi = "10.1103/PhysRevLett.99.241102",
    journal = "Phys. Rev. Lett.",
    volume = "99",
    pages = "241102",
    year = "2007"
}

@article{Hannam:2008sg,
    author = "Hannam, Mark and Husa, Sascha and Ohme, Frank and Bruegmann, Bernd and O'Murchadha, Niall",
    title = "{Wormholes and trumpets: The Schwarzschild spacetime for the moving-puncture generation}",
    eprint = "0804.0628",
    archivePrefix = "arXiv",
    primaryClass = "gr-qc",
    doi = "10.1103/PhysRevD.78.064020",
    journal = "Phys. Rev. D",
    volume = "78",
    pages = "064020",
    year = "2008"
}

@article{Baumgarte:2007ht,
    author = "Baumgarte, Thomas W. and Naculich, Stephen G.",
    title = "{Analytical representation of a black hole puncture solution}",
    eprint = "gr-qc/0701037",
    archivePrefix = "arXiv",
    reportNumber = "BOW-PH-138",
    doi = "10.1103/PhysRevD.75.067502",
    journal = "Phys. Rev. D",
    volume = "75",
    pages = "067502",
    year = "2007"
}

@article{Brown:2007tb,
    author = "Brown, J. David",
    title = "{Puncture Evolution of Schwarzschild Black Holes}",
    eprint = "0705.1359",
    archivePrefix = "arXiv",
    primaryClass = "gr-qc",
    doi = "10.1103/PhysRevD.77.044018",
    journal = "Phys. Rev. D",
    volume = "77",
    pages = "044018",
    year = "2008"
}

@article{Dennison:2014sma,
    author = "Dennison, Kenneth A. and Baumgarte, Thomas W.",
    title = "{A Simple Family of Analytical Trumpet Slices of the Schwarzschild Spacetime}",
    eprint = "1403.5484",
    archivePrefix = "arXiv",
    primaryClass = "gr-qc",
    doi = "10.1088/0264-9381/31/11/117001",
    journal = "Class. Quant. Grav.",
    volume = "31",
    pages = "117001",
    year = "2014"
}

@article{Ohme:2009gn,
    author = "Ohme, Frank and Hannam, Mark and Husa, Sascha and Murchadha, Niall O",
    title = "{Stationary hyperboloidal slicings with evolved gauge conditions}",
    eprint = "0905.0450",
    archivePrefix = "arXiv",
    primaryClass = "gr-qc",
    reportNumber = "AEI-2009-043",
    doi = "10.1088/0264-9381/26/17/175014",
    journal = "Class. Quant. Grav.",
    volume = "26",
    pages = "175014",
    year = "2009"
}

@article{Buchman:2009ew,
    author = "Buchman, Luisa T. and Pfeiffer, Harald P. and Bardeen, James M.",
    title = "{Black hole initial data on hyperboloidal slices}",
    eprint = "0907.3163",
    archivePrefix = "arXiv",
    primaryClass = "gr-qc",
    doi = "10.1103/PhysRevD.80.084024",
    journal = "Phys. Rev. D",
    volume = "80",
    pages = "084024",
    year = "2009"
}

@article{Schinkel:2013zm,
    author = "Schinkel, David and Ansorg, Marcus and Panosso Macedo, Rodrigo",
    title = "{Initial data for perturbed Kerr black holes on hyperboloidal slices}",
    eprint = "1301.6984",
    archivePrefix = "arXiv",
    primaryClass = "gr-qc",
    doi = "10.1088/0264-9381/31/16/165001",
    journal = "Class. Quant. Grav.",
    volume = "31",
    pages = "165001",
    year = "2014"
}

@article{Thornburg:2004dv,
    author = "Thornburg, Jonathan",
    title = "{Black hole excision with multiple grid patches}",
    eprint = "gr-qc/0404059",
    archivePrefix = "arXiv",
    reportNumber = "AEI-2004-032",
    doi = "10.1088/0264-9381/21/15/004",
    journal = "Class. Quant. Grav.",
    volume = "21",
    pages = "3665--3692",
    year = "2004"
}

@article{Pollney:2009yz,
    author = "Pollney, Denis and Reisswig, Christian and Schnetter, Erik and Dorband, Nils and Diener, Peter",
    title = "{High accuracy binary black hole simulations with an extended wave zone}",
    eprint = "0910.3803",
    archivePrefix = "arXiv",
    primaryClass = "gr-qc",
    doi = "10.1103/PhysRevD.83.044045",
    journal = "Phys. Rev. D",
    volume = "83",
    pages = "044045",
    year = "2011"
}

@article{Reisswig:2012nc,
    author = {Reisswig, C. and Haas, R. and Ott, C. D. and Abdikamalov, E. and M{\"o}sta, P. and Pollney, D. and Schnetter, E.},
    title = "{Three-Dimensional General-Relativistic Hydrodynamic Simulations of Binary Neutron Star Coalescence and Stellar Collapse with Multipatch Grids}",
    eprint = "1212.1191",
    archivePrefix = "arXiv",
    primaryClass = "astro-ph.HE",
    doi = "10.1103/PhysRevD.87.064023",
    journal = "Phys. Rev. D",
    volume = "87",
    number = "6",
    pages = "064023",
    year = "2013"
}

@article{Bruegmann:2006ulg,
    author = "Bruegmann, Bernd and Gonzalez, Jose A. and Hannam, Mark and Husa, Sascha and Sperhake, Ulrich and Tichy, Wolfgang",
    title = "{Calibration of Moving Puncture Simulations}",
    eprint = "gr-qc/0610128",
    archivePrefix = "arXiv",
    doi = "10.1103/PhysRevD.77.024027",
    journal = "Phys. Rev. D",
    volume = "77",
    pages = "024027",
    year = "2008"
}

@article{Schnetter:2003rb,
    author = "Schnetter, Erik and Hawley, Scott H. and Hawke, Ian",
    title = "{Evolutions in 3-D numerical relativity using fixed mesh refinement}",
    eprint = "gr-qc/0310042",
    archivePrefix = "arXiv",
    reportNumber = "AEI-2003-078",
    doi = "10.1088/0264-9381/21/6/014",
    journal = "Class. Quant. Grav.",
    volume = "21",
    pages = "1465--1488",
    year = "2004"
}

@article{Rashti:2023wfe,
    author = "Rashti, Alireza and Bhattacharyya, Maitraya and Radice, David and Daszuta, Boris and Cook, William and Bernuzzi, Sebastiano",
    title = "{Adaptive mesh refinement in binary black holes simulations}",
    eprint = "2312.05438",
    archivePrefix = "arXiv",
    primaryClass = "gr-qc",
    doi = "10.1088/1361-6382/ad36a5",
    journal = "Class. Quant. Grav.",
    volume = "41",
    number = "9",
    pages = "095001",
    year = "2024"
}

@article{Clough:2015sqa,
    author = "Clough, Katy and Figueras, Pau and Finkel, Hal and Kunesch, Markus and Lim, Eugene A. and Tunyasuvunakool, Saran",
    title = "{GRChombo : Numerical Relativity with Adaptive Mesh Refinement}",
    eprint = "1503.03436",
    archivePrefix = "arXiv",
    primaryClass = "gr-qc",
    reportNumber = "KCL-PH-TH-2015-40",
    doi = "10.1088/0264-9381/32/24/245011",
    journal = "Class. Quant. Grav.",
    volume = "32",
    number = "24",
    pages = "245011",
    year = "2015"
}

@article{Sarshar2019,
  title={Design of High-Order Decoupled Multirate {GARK} Schemes},
  volume={41}, ISSN={1095-7197}, DOI={10.1137/18M1182875}, number={2},
  journal={SIAM Journal on Scientific Computing},
  publisher={Society for Industrial \& Applied Mathematics (SIAM)},
  author={Sarshar, Arash and Roberts, Steven and Sandu, Adrian},
  year={2019}, pages={A816--A847},
  eprint={1804.07716}, archivePrefix={arXiv}, primaryClass={math.NA}
}

@article{Gunther2015,
  title={Multirate generalized additive {Runge} {Kutta} methods},
  volume={133}, ISSN={0945-3245}, DOI={10.1007/s00211-015-0756-z}, number={3},
  journal={Numerische Mathematik},
  publisher={Springer Science and Business Media LLC},
  author={G{\"u}nther, Michael and Sandu, Adrian},
  year={2015}, pages={497--524}
}

@article{Sandu2015,
  title={A Generalized-Structure Approach to Additive {Runge--Kutta} Methods},
  volume={53}, ISSN={1095-7170}, DOI={10.1137/130943224}, number={1},
  journal={SIAM Journal on Numerical Analysis},
  publisher={Society for Industrial \& Applied Mathematics (SIAM)},
  author={Sandu, Adrian and G{\"u}nther, Michael},
  year={2015}, pages={17--42}
}

@article{Mattsson2004,
  title={Stable and Accurate Artificial Dissipation},
  volume={21}, ISSN={1573-7691}, DOI={10.1023/B:JOMP.0000027955.75872.3f}, number={1},
  journal={Journal of Scientific Computing},
  publisher={Springer Science and Business Media LLC},
  author={Mattsson, Ken and Sv{\"a}rd, Magnus and Nordstr{\"o}m, Jan},
  year={2004}, pages={57--79}
}

@book{Gustafsson2013,
  title={Time-Dependent Problems and Difference Methods},
  ISBN={9781118548448}, DOI={10.1002/9781118548448},
  publisher={Wiley},
  author={Gustafsson, Bertil and Kreiss, Heinz-Otto and Oliger, Joseph},
  year={2013}
}

@article{Friedrich1983,
  title={Cauchy problems for the conformal vacuum field equations in general relativity},
  volume={91}, ISSN={1432-0916}, DOI={10.1007/BF01206015}, number={4},
  journal={Communications in Mathematical Physics},
  publisher={Springer Science and Business Media LLC},
  author={Friedrich, Helmut},
  year={1983}, pages={445--472}
}

@article{Ronchi1996,
  title={The ``Cubed Sphere'': A New Method for the Solution of Partial Differential Equations in Spherical Geometry},
  volume={124}, ISSN={0021-9991}, DOI={10.1006/jcph.1996.0047}, number={1},
  journal={Journal of Computational Physics},
  publisher={Elsevier BV},
  author={Ronchi, C. and Iacono, R. and Paolucci, P. S.},
  year={1996}, pages={93--114}
}

@misc{Stone2024,
  doi = {10.48550/arXiv.2409.16053},
  author = {Stone, James M. and Mullen, Patrick D. and Fielding, Drummond and Grete, Philipp and Guo, Minghao and Kempski, Philipp and Most, Elias R. and White, Christopher J. and Wong, George N.},
  title = {{AthenaK}: A Performance-Portable Version of the {Athena++} {AMR} Framework},
  year = {2024},
  eprint = {2409.16053}, archivePrefix = {arXiv}, primaryClass = {astro-ph.IM}
}

@article{York:1973ia, author="York, Jr., James W.", title="{Conformally invariant orthogonal decomposition of symmetric tensors on Riemannian manifolds and the initial value problem of general relativity}", journal="J. Math. Phys.", volume="14", pages="456--464", year="1973", doi="10.1063/1.1666338"}

@article{Cook:2000vr, author="Cook, Gregory B.", title="{Initial data for numerical relativity}", eprint="gr-qc/0007085", archivePrefix="arXiv", journal="Living Rev. Rel.", volume="3", pages="5", year="2000", doi="10.12942/lrr-2000-5"}

@article{Bowen:1980yu, author="Bowen, Jeffrey M. and York, Jr., James W.", title="{Time asymmetric initial data for black holes and black hole collisions}", journal="Phys. Rev. D", volume="21", pages="2047--2056", year="1980", doi="10.1103/PhysRevD.21.2047"}

@article{Liu:2009al, author="Liu, Yuk Tung and Etienne, Zachariah B. and Shapiro, Stuart L.", title="{Evolution of near-extremal-spin black holes using the moving puncture technique}", eprint="1001.4077", archivePrefix="arXiv", primaryClass="gr-qc", journal="Phys. Rev. D", volume="80", pages="121503", year="2009", doi="10.1103/PhysRevD.80.121503"}

@article{Ruchlin:2014zva, author="Ruchlin, Ian and Healy, James and Lousto, Carlos O. and Zlochower, Yosef", title="{Puncture Initial Data for Black-Hole Binaries with High Spins and High Boosts}", eprint="1410.8607", archivePrefix="arXiv", primaryClass="gr-qc", journal="Phys. Rev. D", volume="95", number="2", pages="024033", year="2017", doi="10.1103/PhysRevD.95.024033"}

@article{Ansorg:2004ds, author="Ansorg, Marcus and Br{\"u}gmann, Bernd and Tichy, Wolfgang", title="{A single-domain spectral method for black hole puncture data}", eprint="gr-qc/0404056", archivePrefix="arXiv", journal="Phys. Rev. D", volume="70", pages="064011", year="2004", doi="10.1103/PhysRevD.70.064011"}

@article{Ma:2023qjn,
  author = {Ma, Sizheng and Moxon, Jordan and Scheel, Mark A. and Nelli, Kyle C. and Deppe, Nils and Bonilla, Marceline S. and Kidder, Lawrence E. and Nee, Peter James and Teukolsky, Saul A.},
  title = {Fully relativistic three-dimensional {Cauchy}-characteristic matching for physical degrees of freedom},
  journal = {Phys. Rev. D}, volume = {109}, pages = {124027}, year = {2024},
  eprint = {2308.10361}, archivePrefix = {arXiv}, primaryClass = {gr-qc}
}

@article{LIGOScientific:2014pky,
  author = {Aasi, J. and others},
  collaboration = {LIGO Scientific},
  title = {Advanced {LIGO}},
  journal = {Class. Quantum Grav.}, volume = {32}, pages = {074001}, year = {2015},
  eprint = {1411.4547}, archivePrefix = {arXiv}, primaryClass = {gr-qc}
}

@article{VIRGO:2014yos,
  author = {Acernese, F. and others},
  collaboration = {VIRGO},
  title = {Advanced {Virgo}: a second-generation interferometric gravitational wave detector},
  journal = {Class. Quantum Grav.}, volume = {32}, pages = {024001}, year = {2015},
  eprint = {1408.3978}, archivePrefix = {arXiv}, primaryClass = {gr-qc}
}

@article{KAGRA:2020tym,
  author = {Akutsu, T. and others},
  collaboration = {KAGRA},
  title = {Overview of {KAGRA}: Detector design and construction history},
  journal = {Prog. Theor. Exp. Phys.}, volume = {2021}, pages = {05A101}, year = {2021},
  eprint = {2005.05574}, archivePrefix = {arXiv}, primaryClass = {physics.ins-det}
}

@misc{LISA:2017pwj,
  author = {Amaro-Seoane, Pau and others},
  collaboration = {LISA},
  title = {Laser Interferometer Space Antenna},
  year = {2017},
  eprint = {1702.00786}, archivePrefix = {arXiv}, primaryClass = {astro-ph.IM}
}

@article{Punturo:2010zz,
  author = {Punturo, M. and others},
  title = {The {Einstein Telescope}: A third-generation gravitational wave observatory},
  journal = {Class. Quantum Grav.}, volume = {27}, pages = {194002}, year = {2010}
}

@article{Reitze:2019iox,
  author = {Reitze, David and others},
  title = {Cosmic {Explorer}: The {U.S.} Contribution to Gravitational-Wave Astronomy beyond {LIGO}},
  journal = {Bull. Am. Astron. Soc.}, volume = {51}, pages = {035}, year = {2019},
  eprint = {1907.04833}, archivePrefix = {arXiv}, primaryClass = {astro-ph.IM}
}

@article{Purrer:2019jcp,
  author = {P\"urrer, Michael and Haster, Carl-Johan},
  title = {Gravitational waveform accuracy requirements for future ground-based detectors},
  journal = {Phys. Rev. Res.}, volume = {2}, pages = {023151}, year = {2020},
  eprint = {1912.10055}, archivePrefix = {arXiv}, primaryClass = {gr-qc}
}

@article{Pretorius:2004jg,
    author = "Pretorius, Frans",
    title = "{Numerical relativity using a generalized harmonic decomposition}",
    eprint = "gr-qc/0407110",
    archivePrefix = "arXiv",
    doi = "10.1088/0264-9381/22/2/014",
    journal = "Class. Quant. Grav.",
    volume = "22",
    pages = "425--452",
    year = "2005"
}

@article{Pretorius:2005gq,
    author = "Pretorius, Frans",
    title = "{Evolution of binary black hole spacetimes}",
    eprint = "gr-qc/0507014",
    archivePrefix = "arXiv",
    doi = "10.1103/PhysRevLett.95.121101",
    journal = "Phys. Rev. Lett.",
    volume = "95",
    pages = "121101",
    year = "2005"
}

@article{Lindblom:2005qh,
    author = "Lindblom, Lee and Scheel, Mark A. and Kidder, Lawrence E. and Owen, Robert and Rinne, Oliver",
    title = "{A new generalized harmonic evolution system}",
    eprint = "gr-qc/0512093",
    archivePrefix = "arXiv",
    doi = "10.1088/0264-9381/23/16/S09",
    journal = "Class. Quant. Grav.",
    volume = "23",
    pages = "S447--S462",
    year = "2006"
}

@article{Shibata:1995we,
    author = "Shibata, Masaru and Nakamura, Takashi",
    title = "{Evolution of three-dimensional gravitational waves: Harmonic slicing case}",
    doi = "10.1103/PhysRevD.52.5428",
    journal = "Phys. Rev. D",
    volume = "52",
    pages = "5428--5444",
    year = "1995"
}

@article{Baumgarte:1998te,
    author = "Baumgarte, Thomas W. and Shapiro, Stuart L.",
    title = "{On the numerical integration of Einstein's field equations}",
    eprint = "gr-qc/9810065",
    archivePrefix = "arXiv",
    doi = "10.1103/PhysRevD.59.024007",
    journal = "Phys. Rev. D",
    volume = "59",
    pages = "024007",
    year = "1998"
}

@article{Bona:2003fj,
    author = "Bona, C. and Ledvinka, T. and Palenzuela, C. and Zacek, M.",
    title = "{General covariant evolution formalism for numerical relativity}",
    eprint = "gr-qc/0302083",
    archivePrefix = "arXiv",
    doi = "10.1103/PhysRevD.67.104005",
    journal = "Phys. Rev. D",
    volume = "67",
    pages = "104005",
    year = "2003"
}

@article{Alic:2011gg,
    author = "Alic, Daniela and Bona-Casas, Carles and Bona, Carles and Rezzolla, Luciano and Palenzuela, Carlos",
    title = "{Conformal and covariant formulation of the Z4 system with constraint-violation damping}",
    eprint = "1106.2254",
    archivePrefix = "arXiv",
    primaryClass = "gr-qc",
    doi = "10.1103/PhysRevD.85.064040",
    journal = "Phys. Rev. D",
    volume = "85",
    pages = "064040",
    year = "2012"
}
\end{document}